\documentclass[aps,prx,reprint,superscriptaddress,nofootinbib,floatfix]{revtex4-2}
\usepackage{graphicx}
\usepackage{placeins}
\usepackage{amsmath,amssymb}
\usepackage{booktabs}
\usepackage{hyperref}
\usepackage{xcolor}\definecolor{blue}{HTML}{001C7F}\definecolor{red}{HTML}{8C0800}

\newcommand{\newtext}[1]{#1}
\newcommand{\dmodel}{d_{\mathrm{m}}}
\newcommand{\kpe}{k_{\mathrm{PE}}}
\renewcommand{\epsilon}{\varepsilon}
\begin{document}

\title{A code-agnostic streaming AI decoder for real-time quantum error correction}

\author{Samira Sayedsalehi}
\affiliation{Department of Electrical Engineering and Computer Science, University of California, Irvine, CA, USA}
\author{Fabian Finger}
\affiliation{NVIDIA Corporation, Santa Clara, CA, USA}
\author{Krysta Svore}
\affiliation{NVIDIA Corporation, Santa Clara, CA, USA}

\author{Nader Bagherzadeh}
\affiliation{Department of Electrical Engineering and Computer Science, University of California, Irvine, CA, USA}
\author{Taylor L. Patti}
\affiliation{NVIDIA Corporation, Santa Clara, CA, USA}

\begin{abstract}
Realizing fault-tolerant quantum computation will require accurate real-time decoders and ongoing code innovation. However, many decoders target just one code family, operate offline, or process every detector even when few events occur. To address these limitations, we introduce the Generalized Sparse Mamba Decoder (GSMD), a neural decoder for real-time streaming across diverse codes. It processes sparse sequences of detection events in linear time, avoiding the quadratic cost of full self-attention. We train its selective state-space models using the circuit's detector error model to capture memory-experiment event correlations. In simulations of 120 syndrome extraction rounds under SI1000 circuit-level noise, the same architecture decodes surface, color, and bivariate bicycle codes at $3.9$ to $18.3~\mu\mathrm{s}$ per round on one NVIDIA GB200 GPU, faster than all matched GPU baselines. GSMD is less accurate than offline TCBP-JOBS, but decodes 2.8x to 90.2x faster. On the surface code, GSMD lowers the logical error rate by up to 68\% relative to uncorrelated minimum-weight perfect matching and outperforms correlated matching through~$d=7$. On the superdense color code, its mean logical error rate is 67\% to 85\% lower than that of Chromobius at~$d=5$ to~$11$. On the~$[[72,12,6]]$ bivariate bicycle code, it achieves 83 times the throughput of sliding-window Relay-BP at a 37\% higher logical error rate, and with 64 parallel blocks the compute cost falls to $0.24~\mu\mathrm{s}$ per logical qubit per round. On experimental data from Google's Sycamore and Willow processors, three-model ensembles match or outperform tensor-network decoding at~$d=3$ and~$5$ and come within 1\% of the Libra decoder at~$d=7$ in the~$X$-basis. These results demonstrate that a single sparse architecture with linear attention can decode fundamentally distinct quantum codes with competitive accuracy in real-time.
\end{abstract}
% record (abstract): Sycamore d3 Z, results_sycamore_d3_real_data.md run B; Willow d3 Z weighted fit,
% results_willow_d3_real_data.md run C (X basis: 7.13 against Libra 7.22).

\maketitle

\section{Introduction}

Fault-tolerant quantum computation will place stringent demands on quantum error correction (QEC) decoders. Not only must QEC decoders be fast and reactive enough to keep pace with a stream of syndrome measurements from the quantum device, they must also be accurate enough to operate below threshold, so that higher-distance codes produce lower logical error rates~\cite{battistelRealtimeDecodingFaulttolerant2023,demartiioliusDecodingAlgorithmsSurface2024}.

Many decoders deployed in modern experiments are traditional algorithms tailored to specific code families or use cases. Examples include minimum-weight perfect matching (MWPM) and its correlated variants for the surface code~\cite{pymatching2,fowler2013,beliefmatching2023}, tensor network~\cite{sycamore2023} and most likely error decoders~\cite{tesseract2025,javed2026tesseract,wu2025parity} for near-optimal accuracy, belief propagation with ordered statistics postprocessing~\cite{panteleev2021,roffe2020} for quantum low-density parity-check (qLDPC) codes~\cite{bravyi2024}, and dedicated decoders such as Chromobius for the color code~\cite{chromobius2023}. Many algorithmic decoders trade accuracy for speed, and while recent belief-propagation methods aim to combine high accuracy with real-time decoding on parallel hardware~\cite{relaybp2025,tcbpjobs2026,bplsd2025}, adapting and tuning these decoders for new circuits requires considerable effort and may increase requisite compute time.

Neural decoders, by contrast, learn the decoding rule from training samples. For a fixed network and input length, their inference cost is consistent while, in some regimes, neural decoders can match the accuracy of slower algorithmic decoders. One such decoder, AlphaQubit~\cite{alphaqubit2024}, demonstrated that a recurrent transformer pretrained on simulated data and fine-tuned on data from Google's Sycamore processor can decode the surface code more accurately than the algorithmic decoders tested in that study. Likewise, AlphaQubit~2~\cite{alphaqubit2} was among the most accurate decoders evaluated on data from the distance-5 and distance-7 surface-code memories of Google's Willow processor~\cite{willow2024}. A single network covers all the distances it was trained on, while a separate variant achieves feasibly real-time throughput on a Trillium TPU. Other neural architectures include graph neural networks on the detector graph~\cite{lange2025} and state-space models based on Mamba~\cite{lee2025mamba,sayedsalehi2026}. For qLDPC codes, examples include a learned message-passing decoder~\cite{maan2024} and, for bivariate bicycle codes, a recurrent transformer~\cite{blue2026} and a masked diffusion model~\cite{liuDecodingQuantumLow2025}. Streaming convolutional decoders have also been developed for bivariate bicycle codes~\cite{liang2026streaming} and surface codes~\cite{chen2026loss}. Many of these decoders encode the stabilizer structure through lattice positions, stabilizer types ($X$ or $Z$), or a Tanner graph connecting stabilizers to data qubits. Adapting these decoders to a different code family often requires a new input representation. Furthermore, many of these architectures process each stabilizer in every round, even when only a few percent of the detectors fire, as in the simulations summarized in Table~\ref{tab:codes}.

Recently, adaptable decoders that are effective for diverse code families have garnered increased attention. The advantages of these code-agnostic decoders extend far beyond the convenience of avoiding bespoke implementations. As modern hardware and codes are evolving in tandem, single experiments now explore a myriad of codes and syndrome-extraction circuits in short succession. A code-agnostic decoder that requires only a simple description for every distinct stabilizer circuit can decode a new code or circuit as soon as it is proposed. More broadly, such a decoder is a step toward architectures with less human inductive bias. That is, GSMD minimizes ad hoc circuit analysis for decoder design, as the structure of the code enters directly through a generic description of its faults. While the features the GSMD builds from simple noise-level descriptions are but a modest step in this data-driven direction, such a pivot is both timely and vital, as throughout machine learning's development, learned data-driven representations have ultimately overtaken hand-crafted ones.

\newcommand{\gsmdarchitecturefigure}{%
\begin{figure*}[tp]
\includegraphics[width=\textwidth]{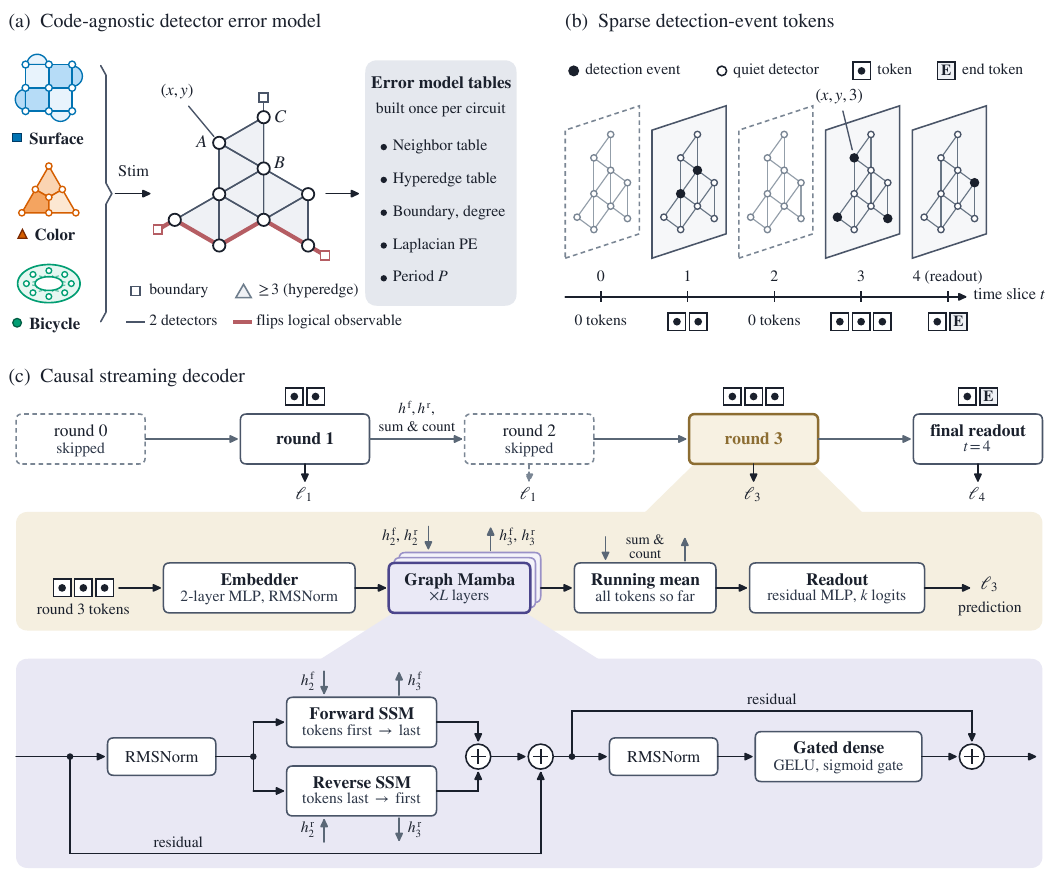}
\caption{\textbf{GSMD architecture.} (a) GSMD describes each circuit by its detector coordinates and DEM. The DEM specifies the probability of each fault mechanism and which detectors (circles) and logical observables it flips. Edges connecting two detectors represent fault components that flip both detectors. A component that flips only one detector is represented by an edge connecting it to a virtual boundary (square). Each triangle represents a hyperedge, that is, a fault mechanism that flips three detectors. For example, the uppermost triangle represents a fault that flips detectors $A$, $B$, and $C$. Red lines indicate faults that flip a logical observable. For clarity, the illustration is restricted to a single time slice. We compute the tables, including the Laplacian PE and the temporal period $P$, once per circuit and reuse them for every shot. (b) In this example, four rounds of syndrome extraction ($t=0,\ldots,3$) and the final readout ($t=4$) give $T=5$ time slices with $S=9$ spatial positions. We assign one token to each of the six detection events, order the tokens by time slice and spatial position, and append an end token $\mathsf{E}$. One of these events, which is registered by detector $A$ at position $(x,y)$ at $t=3$ in subfigure (a), serves as the example detailed in Sec.~\ref{sec:features}. Token features combine information from the DEM, detector coordinates, and detection events observed so far. (c) \textbf{Causal streaming decoder.} (Top) The logical prediction $\ell_t$ depends only on detection events observed up to and including time slice~$t$. The decoder skips rounds~0 and~2 because no detectors fire. It retains its initial logical prediction of no logical flip in round~0 and the logical prediction $\ell_1$ in round~2. Arrows between time slices indicate the retained scan states $h^{\mathrm{f}}$ and $h^{\mathrm{r}}$, running sum, and token count. The final readout yields logical prediction $\ell_4$. (Middle) The embedder and $L$ Graph Mamba layers produce one output vector per token. The readout maps their running mean to $k$ logits, one for each logical observable. In round~3, this mean includes the two output vectors from round~1 and the three output vectors from round~3. (Bottom) Each Graph Mamba layer uses two SSMs that process the detection-event tokens within each time slice in opposite directions. Both propagate their respective scan states forward in time. After restoring the original token order in the reverse scan, the layer sums the two outputs for each token and applies a gated dense network, with a residual connection around each stage.}
\label{fig:model}
\end{figure*}
}

\gsmdarchitecturefigure

To pursue these advantages, several recent neural decoders aim to generalize across codes. Yan et al.~\cite{yan2026transfer} apply a transformer to surface and bivariate bicycle codes and transfer learned weights between distances within each code family. Assuming perfect syndrome measurements, Bilgin et al.~\cite{bilgin2026graphmp} train a single message-passing model across several qLDPC code families using graphs derived from each code's detector error model (DEM). Three other approaches differ in how they represent the code. 1) GraphQEC~\cite{graphqec2025} runs a temporal graph neural network on the extended Tanner graph of an arbitrary stabilizer code. The graph describes the stabilizer structure of the code, and the network learns the effects of circuit noise from data. Its computational cost scales linearly in the number of rounds, and it has been benchmarked on both color and bivariate bicycle codes, as well as on experimental surface-code data. 2) Cascade~\cite{cascade2026} is a convolutional decoder that exploits the translation symmetry of surface and bivariate bicycle codes and reaches very low logical error rates on the $[[144,12,12]]$ code. Within each code, Cascade applies the same convolutional weights at every stabilizer location in every round. 3) POLYMECHANON~\cite{polymechanon2026} represents the DEM as a graph with one node for each detector, fault mechanism, and logical observable. It uses the same graph construction across code families and decodes all $d$ rounds at once, where $d$ is the code distance. The authors report offline surface-code results up to distance 7 under circuit-level noise, leaving streaming decoding and training on experimental data for future work.

While the above works take steps toward decoder generalization, they fall short of unifying code-structure agnosticism, circuit-level noise streaming, operational efficiency, and accuracy. In this work, we address such previous limitations of code-agnostic architectures by presenting the Generalized Sparse Mamba Decoder (GSMD), a sparse, accurate, code-agnostic neural decoder designed for real-time streaming whose recurrent scans scale linearly with the number of detection events. We train separate models for each code and distance (Table~\ref{tab:runs}). GSMD requires only the DEM and detector coordinates to meaningfully embed a stabilizer circuit. The DEM specifies the probability of each fault mechanism and which detectors and logical observables it flips, while the coordinates locate each detector in space and time. Without enforcing any other circuit structure, this information, along with current and previous detector outcomes, is then used to build a set of features that capture correlations from faults that flip more than two detectors. Such faults account for over half the summed fault probabilities in the rotating-basis color and bivariate bicycle circuits in Table~\ref{tab:codes}.

As in the original Sparse Mamba Decoder (SMD)~\cite{sayedsalehi2026}, we form one token per detection event in a sparse representation of these features. This is distinct from dense models like GraphQEC, Cascade, and POLYMECHANON~\cite{graphqec2025,cascade2026,polymechanon2026}, which form a representation for every stabilizer or detector location, including those that do not register a detection event in a given round. In particular, for a fixed network, the cost of our recurrent scans scales linearly with the number of detection events rather than with the total number of detectors or fault mechanisms. We note that GSMD generalizes SMD, which decodes the surface code by applying the selective state-space model (SSM) Mamba~\cite{mamba2023} to one token per detection event. As each detector time slice becomes available, the decoder can predict which logical observables have flipped. Decoding is causal across rounds because this logical prediction depends only on the detection events observed so far. By carrying its recurrent state forward, GSMD avoids reprocessing earlier tokens, such that the decoding cost per round is independent of the number of preceding rounds. In our simulations, we observed no statistically significant loss of accuracy when switching from full-shot to streaming decoding (Appendix~\ref{app:chunk_accuracy}).

\begin{figure*}[tp]
\centering
\includegraphics[width=0.985\textwidth]{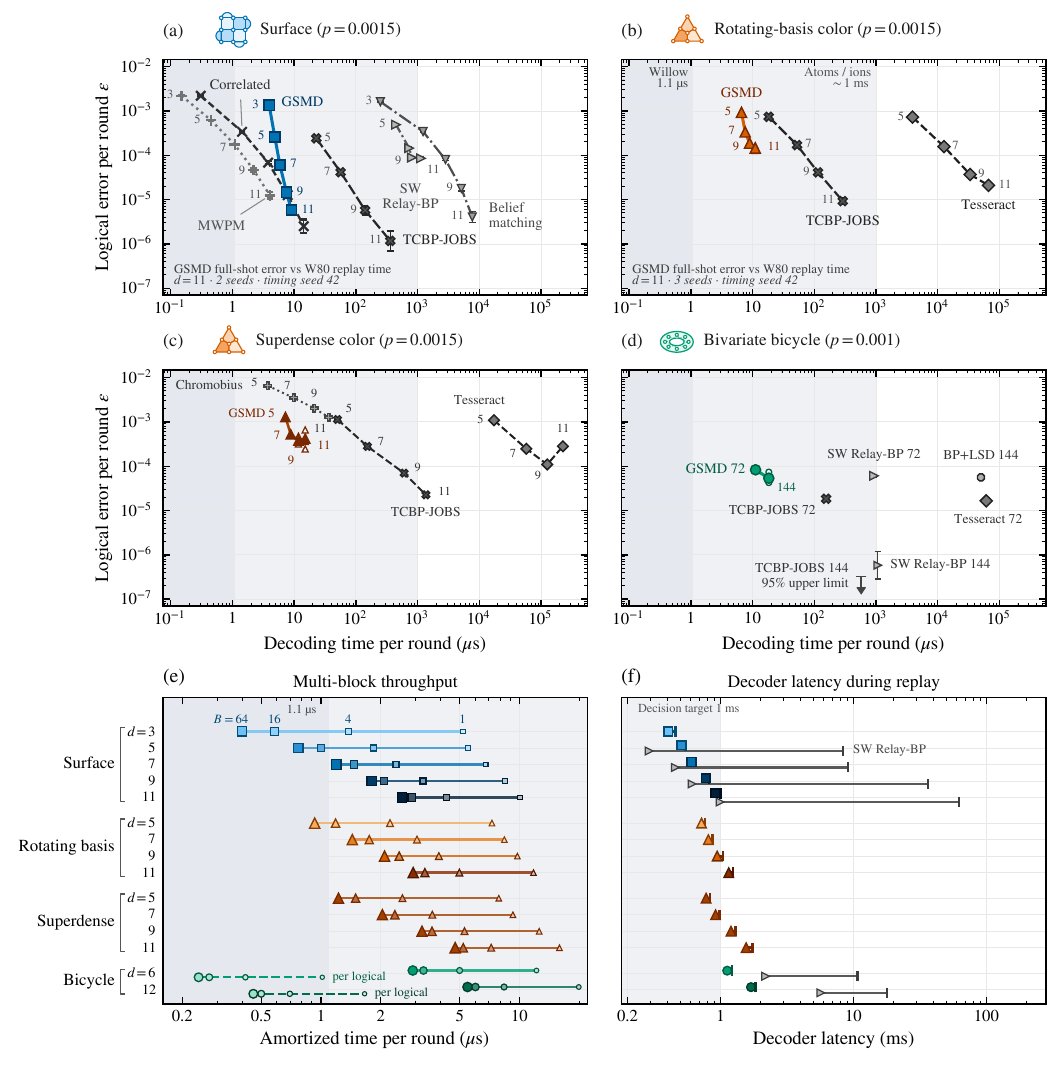}
\caption{\textbf{Accuracy and streaming performance of GSMD across three code families.}
(a--d) Logical error rate per round $\epsilon$ versus decoding time per round for one block over 120 rounds at physical error rate $p$. Numbers give distance in (a--c) and data qubit count in (d). Any wrong logical prediction among 12 observables counts as a block failure in (d). GSMD markers show individual full-shot rates (open) and their mean (filled) at the streaming time of one model on one GB200 GPU. We use three models (two for surface $d=11$). All decoders use the same $100{,}000$ shots per circuit. Reported nonconvergence, timeouts and low confidence count as errors. Baseline bars show $95\%$ Wilson intervals. The arrow marks an upper limit. Shading marks the $1.1~\mu\mathrm{s}$ Willow cycle~\cite{willow2024} and a $1$~ms cycle assumed for neutral atoms~\cite{liang2026streaming} and trapped ions~\cite{meinking2026latency}.
(e) Time per round per block (solid) and per logical qubit (dashed) for $B=1,4,16,64$ independent blocks. We use the batched implementation even at $B=1$. Advancing all blocks takes $B$ times the per-block value.
(f) Median (markers) and 99th percentile (right caps) of decoder latency during replay. With all outcomes in host memory, we time GSMD (colored markers) from the start of the final chunk to the prediction on the CPU, including any wait for earlier GPU work. For sliding-window Relay-BP (gray right-pointing triangles), we time the final window call. Both exclude qubit readout and feedback. Shading marks a $1$~ms target for decoder latency~\cite{kell2026realtime}.}
\label{fig:landscape}
\end{figure*}

We simulate 120-round memory experiments for surface, color, and bivariate bicycle codes. We report paired McNemar comparisons on shared test shots (Appendix~\ref{app:paired}). Figure~\ref{fig:landscape}(a--d) compares GSMD with the reference decoders in accuracy and speed. Its main advantage is speed without specialization: with one architecture for all three code families, GSMD decodes faster per round than any GPU reference decoder in all matched comparisons, with an accuracy trade-off that depends on the code and distance. Its decoding time also depends only weakly on code size. On the surface code, GSMD is more accurate than MWPM at every distance and has roughly one hundred times the throughput of sliding-window Relay-BP at lower logical error rates. On the superdense color code, its mean logical error rate is $67\%$ to $85\%$ below that of Chromobius, and its decoding time per round is orders of magnitude shorter than that of Tesseract. On the $[[72,12,6]]$ bivariate bicycle code, it has more than eighty times the throughput of sliding-window Relay-BP at only a moderately higher logical error rate. Decoding multiple blocks in parallel further reduces the average time per block [Fig.~\ref{fig:landscape}(e)].

For Google's Sycamore and Willow processors, we train in three stages using circuit simulation, fitted DEM sampling, and experimental data fine-tuning. With an ensemble of just three models, GSMD is more accurate than every decoder supplied with the Sycamore data at distance 3 and matches or exceeds tensor-network decoding at distance 5. On Willow, it outperforms all supplied decoders at distance 3 and comes within $1\%$ of Libra at distance 7 in the $X$ basis. This is remarkable, given that Libra~\cite{libra2024} combines many matching decoders for the surface code, such that it is near-optimal but computationally slow. Likewise, while the surface/color code-specific AlphaQubit~2~\cite{alphaqubit2} decoder reaches higher accuracy on this data, it processes every stabilizer in every round, rendering it a computationally expensive decoder ansatz. GSMD achieves this accuracy on Willow with the same architecture used for the other code families. We construct its input features from the fitted DEM and detector coordinates, and fine-tune the model on experimental data.

\section{Decoder}

\subsection{Detector error models for a code-agnostic architecture}
\label{sec:dem}

In memory experiments, a logical state is prepared, it undergoes $R$ rounds of syndrome extraction, and its data qubits are measured. In each round, a set of stabilizers is measured. A detector specifies a set of measurement outcomes whose parity is fixed in the absence of noise. A detection event occurs when the measured parity differs from this value. For example, in the surface code, two consecutive measurements of the same stabilizer yield identical outcomes in the absence of noise. Their parity is therefore even. The decoder's task is to infer from the observed detection events which logical observables have been flipped.

In the GSMD architecture, a common description of stabilizer circuits enables the same neural network architecture to decode different families of quantum error-correcting codes. This description consists of the DEM and detector coordinates, as illustrated in Fig.~\ref{fig:model}(a) for the surface, color, and bivariate bicycle codes. For each fault mechanism, the DEM specifies its probability of occurring as well as the detectors and logical observables that it flips. GSMD does not require a lattice description, code distance, or separate stabilizer-type feature to generalize to distinct codes. For the bivariate bicycle codes, the check type distinguishes detectors at the same spatial coordinates (Appendix~\ref{app:features}).

Each detector has coordinate set $(x,y,t)$, where $(x,y)$ specifies its spatial position and all detectors with the same time coordinate $t$ form a \emph{time slice}. More specifically, round $t$ of syndrome extraction produces time slice $t$, and the final measurement of the data qubits produces one additional time slice. From the DEM and detector coordinates, we compute the following quantities once per circuit, as illustrated in Fig.~\ref{fig:model}(a).
\begin{itemize}
\item \emph{Neighbor table.} Whenever possible, we decompose fault mechanisms into components that flip one or two detectors. For example, a fault that flips detectors $A$, $B$, and $C$ in Fig.~\ref{fig:model}(a) can be decomposed into an edge connecting $A$ and $B$ and an edge connecting $C$ to the boundary. For each detector, we record the positions and time offsets of its neighbors.
\item \emph{Hyperedge table.} In the undecomposed error model, the same fault mechanism is represented by a single hyperedge connecting $A$, $B$, and $C$. We retain this information to identify groups of detection events that can be explained by a common fault.
\item \emph{Boundaries and degree.} An edge connecting a detector to the boundary, as shown for $C$ in Fig.~\ref{fig:model}(a), represents a component that flips only that detector. For each detector, we record whether such components exist, their combined probability, the number of neighboring detectors, and the sum of the probabilities of all components involving that detector.
\item \emph{Laplacian positional encoding (PE).} To capture the connectivity of each detector beyond its immediate neighborhood, we supplement its spatial coordinates with the corresponding entries of $\kpe$ eigenvectors of the normalized Laplacian of the spatial neighbor graph~\cite{dwivedi2023}.
\item \emph{Temporal period.} The measurement basis repeats every round for the surface code and every three rounds for the rotating-basis color code, giving $P=1$ and $P=3$, respectively. In the latter case, two faults can produce the same pattern of detection events one round apart, yet only one flips the logical observable. We determine the period $P$ as described in Appendix~\ref{app:features} and use the phase $t\bmod P$ to look up the neighbors, hyperedges, and detector statistics at each position.
\end{itemize}

For simplicity, Fig.~\ref{fig:model}(a) shows only fault mechanisms involving detectors within a single time slice. A fault can, however, give rise to detection events in different time slices. For example, a fault may flip two detectors at time $t$ and a third at time $t+1$. We associate such a mechanism with the detector at $t+1$, when all three detector outcomes are available. We explicitly account for mechanisms involving up to four detectors (Appendix~\ref{app:features}) and investigate the contribution of the undecomposed error-model features to decoding accuracy in Appendix~\ref{sec:ablation}. For the simulated benchmarks, we obtain the DEM and detector coordinates from \href{https://github.com/quantumlib/Stim/blob/v1.15.0/doc/python_api_reference_vDev.md}{Stim}~\cite{stim2021}. For Sycamore and Willow, we use the fitted DEMs supplied with the experimental data.

\subsection{Sparse detection-event tokens}
\label{sec:features}

At low physical error rates, most detectors remain quiet. We exploit this sparsity by assigning one token to each detection event, also called a defect. The detector outcomes of a complete shot can be represented by a $T \times S$ binary array, where $T$ is the total number of time slices. Each of the $S$ columns has a fixed index $s$ and corresponds to a spatial position $(x,y)$. For the bivariate bicycle codes, $X$ and $Z$ checks at the same position occupy separate columns. The entry in row $t$ and column $s$ is one if the corresponding detector fires in time slice $t$ and zero otherwise. In Fig.~\ref{fig:model}(b), $R=4$ rounds of syndrome extraction combined with the final readout step give $T=5$ time slices, each with $S=9$ spatial positions (see Appendix~\ref{app:features} for other circuit examples). As such, only six of the 45 entries are nonzero in our sparse scheme. We order the corresponding six tokens first by time slice $t$ and then by column index $s$. We can construct the tokens as each time slice becomes available, so the streaming decoder does not need to store the entire array. Besides that of the final readout, a time slice without detection events produces no tokens.

Each token consists of a vector of features. Consider, for example, the detection event registered by detector $A$ at $(x,y,3)$ in Fig.~\ref{fig:model}(b). From the quantities computed in Sec.~\ref{sec:dem}, we obtain its spatial coordinates, Laplacian PE, boundary information, and number of neighbors. The token also encodes the temporal phase $t\bmod P$, which identifies the position of the time slice within the measurement cycle. Among the neighboring detectors observed so far, we compute the fraction that fired. We also compute this fraction separately for neighbors in the current time slice and those in earlier slices. For each of the two preceding time slices, we record whether a detection event occurred at the same position. We also record whether the total number of events at this position up to and including the current slice is even or odd. In our example, the event at $t=3$ is the first at this position, so the parity is odd.

The hyperedge table allows us to identify patterns of detection events consistent with a common fault. Each pattern carries a weight derived from the fault probabilities in the DEM. For each pattern stored for $A$, we check whether all its detectors fired at the expected times. If so, we add its weight to one of two sums, one for pairs of detectors (edges) and the other for groups of three or four (hyperedges). For each sum $w$, we include $\log(1+w)$ in the token. In Fig.~\ref{fig:model}(b), the pattern connecting $A$, $B$, and $C$ contributes nothing to the second sum because $B$ and $C$ remain quiet at $t=3$. For each three- or four-detector hyperedge stored for $A$, we also count how many of its other detectors fired at the times specified by the hyperedge and divide by the number of other detectors. For the hyperedge connecting $A$, $B$, and $C$, this fraction would be $1/2$ if $B$ had fired and $C$ had not. In our example, $B$ and $C$ both remain quiet, so it is zero. We include the largest of these fractions in the token to account for partially observed patterns.

Consider first a code with a single logical observable. Some of the fault mechanisms that flip a given detector also flip the logical observable. The first of two features records the fraction of the total fault probability at the detector's position and phase that comes from these mechanisms. The second depends on the current shot. For each pattern contributing to either sum above, we multiply its weight by the fraction of its fault probability due to mechanisms that flip the logical observable. We sum these contributions, add the weight of single-detector boundary faults that flip the observable, and encode the result $w$ as $\log(1+w)$. When we track several logical observables, we retain these two features for faults that flip at least one of them. We also compute both features separately for each observable. The two bivariate bicycle codes considered here each encode 12 logical qubits, giving $2 \times 12 = 24$ additional features per detection-event token.

For a given circuit, we construct the token features at time slice $t$ from the precomputed quantities and the detector outcomes up to and including $t$. We encode time as \mbox{$\min(t/(T_{\mathrm{train}}-1),\,1)$}, where $T_{\mathrm{train}}$ is the number of time slices in the longest training circuit. This normalization is independent of the total number of time slices $T$ in the experiment being decoded. Table~\ref{tab:features} in Appendix~\ref{app:features} lists all token features.

\begin{figure*}[tp]
\centering
\includegraphics[width=\textwidth]{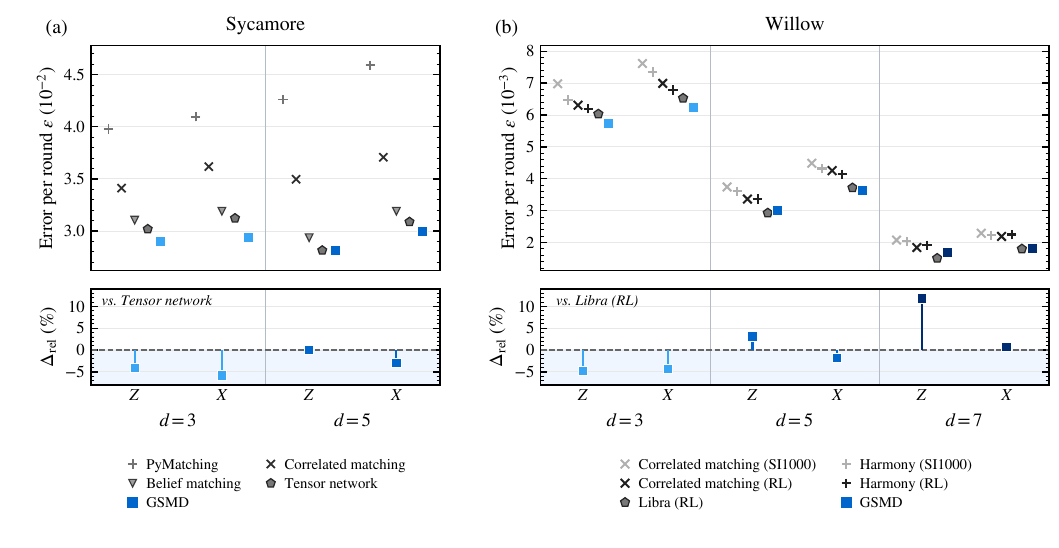}
\caption{\textbf{Logical error rates per round on (a)~Sycamore and (b)~Willow.} For each distance $d$ and measurement basis, we compare the three-model GSMD ensemble (blue squares) with the reference decoders on the same test shots. We obtain $\epsilon$ from unweighted fits to the log fidelity over all $13$ experiment lengths, from $1$ to $25$ rounds on Sycamore and from $10$ to $250$ rounds on Willow. In (b), dark and light gray distinguish the optimized (RL) and SI1000 priors for Harmony and correlated matching. The lower panels show the relative difference $\Delta_{\mathrm{rel}}=(\epsilon_{\mathrm{GSMD}}-\epsilon_{\mathrm{ref}})/\epsilon_{\mathrm{ref}}$ as a percentage on a common scale. We use tensor network decoding as the reference on Sycamore and Libra with the optimized prior on Willow. Negative values favor GSMD. Figure~\ref{fig:hardware_by_round} shows the measured error probabilities and fits.}
\label{fig:real}
\end{figure*}

Finally, we append an end token $\mathsf{E}$ in the last detector time slice ($t=T-1$). It carries only the normalized time and the readout flag, which we also set for all detection events in that slice. The end token allows the decoder to update its final logical prediction even when no detector fires at readout, since the absence of detection events is itself informative.

\subsection{Causal streaming decoder}
\label{sec:stream}

The streaming decoder can process each time slice as soon as its detector outcomes are available. For a given circuit, decoding is causal, meaning that the logical prediction $\ell_t$ depends only on detection events observed up to and including time slice $t$. In the example shown at the top of Fig.~\ref{fig:model}(c), where rounds~0 to~3 correspond to time slices $t=0,\ldots,3$, the decoder skips round~0 because no detection events occur, retaining its initial logical prediction of no logical flip. In round~1, it processes the two tokens and updates its logical prediction to $\ell_1$. Across all time slices, the decoder retains a fixed-size recurrent state. As detailed below, this recurrent state comprises the forward and reverse scan states $(h^{\mathrm{f}},h^{\mathrm{r}})$ of each layer, together with the sum of the output vectors and the token count required to compute the running mean. Since no detection events occur in round~2, both the recurrent state and the logical prediction $\ell_1$ remain unchanged. In round~3, the decoder uses the retained recurrent state to process the three new tokens and update its logical prediction to $\ell_3$. At the final readout ($t=4$), the decoder processes the last detection-event token and the end token $\mathsf{E}$, yielding the final logical prediction $\ell_4$ based on the complete syndrome history. The recurrent state carries information from earlier detection events into each new time slice without reprocessing earlier tokens. For a fixed network, each new token requires the same number of scan updates, independent of the experiment length. The computational cost of the scans therefore varies only with the number of detection events in the current time slice and the presence of the end token.

The middle panel of Fig.~\ref{fig:model}(c) illustrates how the decoder computes the logical prediction $\ell_3$. For each of the three tokens, the embedder maps the features described in Sec.~\ref{sec:features} to a vector of dimension $\dmodel$. The three vectors pass through $L$ successive layers inspired by Graph Mamba~\cite{graphmamba2024}. Each layer updates its forward and reverse scan states from $(h_2^{\mathrm{f}},h_2^{\mathrm{r}})$ to $(h_3^{\mathrm{f}},h_3^{\mathrm{r}})$. Since round~2 contained no detection events, the initial scan states for round~3 are those retained from round~1. The decoder adds the three output vectors of the final layer to the sum of the two output vectors from round~1 and divides the result by five to obtain the running mean. The readout maps this mean to a vector $\ell_3$ of $k$ logits, each representing the predicted log odds of a flip of the corresponding logical observable. A positive logit therefore indicates a predicted logical flip. For the main simulated benchmarks in Table~\ref{tab:runs}, we use a model width of $\dmodel = 512$, with $L = 4$ layers for surface codes and $L = 6$ for color and bivariate bicycle codes. Appendix~\ref{app:features} describes the embedder and readout and provides the parameter counts.

Mamba~\cite{mamba2023} uses an SSM that updates its state once per token. A single forward scan allows earlier tokens to influence later ones. To exchange information in both directions within each time slice, we use two Mamba-3~\cite{mamba3} models with separate weights in each Graph Mamba layer, as shown at the bottom of Fig.~\ref{fig:model}(c). After root mean square normalization (RMSNorm), the forward SSM processes the three tokens of round~3 from first to last, while the reverse SSM processes them from last to first. Both scans advance through the time slices in chronological order and process the end token $\mathsf{E}$ last at the final readout.

The layer restores the original token order for the reverse scan, sums the two scan outputs, and adds the result to its input through a residual connection. After a second RMSNorm, a dense network with a GELU activation computes an update for each token independently. A sigmoid gate controls how much each component of the update contributes to the second residual connection (Appendix~\ref{app:features}). For a fixed network, each update of a scan state requires a fixed number of operations. Since each layer processes every token once in each direction, the computational cost of the two scans scales linearly with the number of tokens (Appendix~\ref{app:gpu_perf}).

\subsection{Streaming execution on GPUs}
\label{sec:gpu_exec}

At a physical error rate of $p = 0.001$, the $d = 5$ surface and rotating-basis color codes each produce fewer than one detection event per round on average. The $[[144,12,12]]$ bivariate bicycle code produces about eight detection events per round (Table~\ref{tab:codes}, $R = 120$ rounds). With so few detection events, individual time slices offer little computational work to offset the GPU's kernel launch overhead. We therefore group up to $W$ consecutive time slices into a chunk and process their tokens in a single GPU pass, batching more detector events together and addressing them with a single set of kernel launches and model-weight loadings. Likewise, the embedding and dense layers process tokens in parallel. For longer token sequences, the GPU also computes the contributions of separate groups of tokens to the recurrent state in parallel, before propagating the state between groups (Appendix~\ref{app:gpu_perf}). Chunking preserves the order in which each scan processes the tokens and requires no retraining. The decoder carries the scan states of each layer, the running sum, and the token count from one chunk to the next. We use $W = 80$ in our main simulated timing benchmarks. In paired tests on simulated shots, we observed no statistically significant loss of decoding accuracy at $W = 80$ compared with either $W = 1$ or full-shot decoding (Appendix~\ref{app:gpu_perf}). This result supports the efficacy of chunked execution for real-time decoding.

In the example of Fig.~\ref{fig:model}(b), a chunk size of $W = 2$ would group time slices~0 and~1 together, followed by slices~2 and~3. The final readout at $t = 4$ would then form a chunk of its own. Whenever a logical decision is required, for example before a conditional logical gate, the decoder can process a partially filled chunk without waiting for further measurements. Decoder latency is defined as the time between receiving the last required detector outcome and returning the logical prediction to the host. This latency determines how long a subsequent conditional operation must wait for the decoder. Although the current chunk contains at most $W$ time slices, any unfinished work on earlier chunks can delay the decision. We report both the decoding time per round and the decoder latency in Sec.~\ref{sec:sim}.

A useful fault-tolerant quantum computer will operate on many logical qubits, so its decoder must serve many code blocks at the same time. Workloads of this size call for hardware with high throughput and large memory, which makes the GPU a natural platform. Multiple code blocks can be decoded independently during memory experiments in which each block has its own stabilizer measurements and errors occur independently across blocks. Consider, for example, a quantum processor storing four logical qubits in four separate surface-code patches. Each patch constitutes one code block and can be decoded using only its own measurement history. We benchmark this setting by processing $B$ independent shots of the same memory circuit concurrently on a single GPU, each representing one code block, with $B$ ranging from $1$ to $64$. The decoder shares the model weights across all blocks while maintaining separate scan states, running sums, and token counts for each block. We report the average decoding time per block per physical round by dividing the total processing time by $BR$ [Fig.~\ref{fig:landscape}(e), Fig.~\ref{fig:latency}(c), and Table~\ref{tab:latency}]. This benchmark measures aggregate throughput for independent memories. Appendix~\ref{app:gpu_perf} describes the GPU implementation and the comparisons of decoding accuracy. Measuring the full reaction time for conditional logical operations while decoding multiple code blocks in parallel remains an important direction for future work.

\section{Training}
\label{sec:training}

A streaming decoder makes logical predictions throughout a memory experiment, but the final logical outcome alone does not tell us whether an earlier logical prediction was correct. After each time slice~$t$ of a simulated circuit, we therefore assign each logical observable a training label that records whether the accumulated errors have flipped it. We obtain these labels by propagating the logical observables backwards through the circuit (Appendix~\ref{app:training}).

We compare each logical prediction with its label and average the binary cross-entropy over all shots, time slices, and logical observables. To give the final logical prediction additional weight, we add the binary cross-entropy at the final readout as a separate term. During training, an auxiliary readout after each Graph Mamba layer also predicts the final logical labels (Appendix~\ref{app:training}).

For the simulated benchmarks, we generate fresh training shots with Stim~\cite{stim2021}. Each optimizer update uses $256$ new shots, so over $0.8$ to $4.5$ million updates a model sees between about $2\times10^{8}$ and $1.2\times10^{9}$ simulated shots, depending on the code and distance (Table~\ref{tab:runs}). We train separate models for each code and distance, including distinct models for the rotating-basis and superdense color-code circuits. The circuit-level noise model for the surface, rotating-basis color, and bivariate bicycle codes is based on SI1000~\cite{gidney2021honeycomb} (\newtext{Appendix~\ref{app:stats}}). For the superdense color code~\cite{chromobius2023}, we use the SI1000 implementation in Chromobius. Table~\ref{tab:runs} lists the physical error rates sampled around each code's operating point. We progressively increase the maximum circuit length to $R=120$ rounds, sampling the available lengths with probabilities proportional to $R$ (Appendix~\ref{sec:ablation}).

For Sycamore and Willow, the limited number of experimental shots makes it challenging to train a neural decoder on device measurements alone. We therefore start with simulated data and progressively adapt the decoder to the noise characteristics of each device, as was also done for AlphaQubit~\cite{alphaqubit2024} and AlphaQubit~2~\cite{alphaqubit2}. For each combination of processor, code distance, and measurement basis, we train separate models in three stages. We first simulate the device circuits, then sample shots from the fitted DEM supplied with each experiment, and finally fine-tune the decoder on experimental shots. \newtext{Lange et al.~\cite{lange2026modular} use the same sequence of training stages for a recurrent graph decoder.} The fitted DEM and the circuit's detector coordinates determine the detector tables in all three stages. Circuit simulation provides labels for every time slice in the first stage. For Willow, these labels track the accumulated Pauli error and exclude errors that flip only the final measurement record (Appendix~\ref{app:device_training}). In the second and third stages, only the final logical labels are available, since both DEM sampling and the experiment provide the logical outcome only at the end of a shot. We therefore omit the loss averaged over time slices and retain the final-readout and auxiliary losses. For each patch, measurement basis, and experiment length, the experiments provide $50{,}000$ shots, which we split into $25{,}000$ for fine-tuning, $10{,}000$ for validation, and $15{,}000$ held out for testing (Appendix~\ref{app:experimental_data}). Fine-tuning lasts six epochs for Willow at $d=3$ and ten for all other configurations, with each experimental training shot used once per epoch. Appendix~\ref{app:training} gives the optimization details and training schedules, and Sec.~\ref{sec:real} describes the experimental data and evaluation.

\section{Results}

\subsection{Benchmarking protocol}\label{sec:benchmarking}

We first investigate how the accuracy and decoding time of GSMD vary across diverse families of quantum error-correcting codes. Specifically, we consider the surface code~\cite{dennis2002} in its rotated layout at distances $d=3$ to $11$, the triangular color code~\cite{bombin2006} at distances $d=5$ to $11$, and the $[[72,12,6]]$ and $[[144,12,12]]$ bivariate bicycle codes~\cite{bravyi2024}. For the color code, we study both rotating-basis and superdense syndrome extraction circuits~\cite{chromobius2023}. While the surface and color codes encode a single logical qubit, the bivariate bicycle codes require the decoder to predict twelve logical observables simultaneously. We hold the physical error rate fixed across all three code families to isolate the effect of circuit structure on correlations between detection events. At $p=0.001$, fault mechanisms that flip more than two detectors account for less than a quarter of the summed fault probabilities in the surface code, but more than half in both the rotating-basis color code and the bivariate bicycle codes (Table~\ref{tab:codes}). Each edge in a matching graph represents a fault component that flips one or two detectors. A single fault that flips more detectors can introduce correlations between edges. The three code families therefore test GSMD in both regimes. In the $120$-round circuits for both bivariate bicycle codes, roughly four times as many merged fault mechanisms flip five to nine detectors as flip four or fewer.

For each circuit and distance, we simulate $Z$-basis memory experiments with $R=120$ rounds of syndrome extraction. Following AlphaQubit~2~\cite{alphaqubit2}, we use a physical error rate of $p=0.0015$ for the surface and color codes. For both bivariate bicycle codes, we use $p=0.001$, one of the physical error rates studied by Bravyi et al.~\cite{bravyi2024}. Each test set contains $100{,}000$ shots. For selected additional comparisons, we use the same subset of $10{,}000$ shots for both decoders. We use McNemar's test~\cite{mcnemar1947} to compare the paired outcomes (Appendix~\ref{app:stats}). A shot fails if the decoder predicts any logical observable incorrectly. Following previous benchmarks of belief propagation decoders~\cite{relaybp2025,wang2026parallelbp}, we also count reported failures to converge as decoding failures, even when the returned logical prediction is correct. To assess the sensitivity of our results to this convention, we additionally compare GSMD with sliding-window Relay-BP using only the returned predictions. For nine of the $41$ CPU comparisons in Table~\ref{tab:baselines}, only the returned logical predictions are available (Appendix~\ref{app:stats}). These comprise belief matching through surface-code distance~9, Chromobius at all four distances and BP+OSD on $[[72,12,6]]$. From the fraction $F$ of failed shots, we calculate the effective logical error rate per round as $\epsilon=\tfrac{1}{2}[1-(1-2F)^{1/R}]$ for $F<1/2$. To quantify how rapidly the logical error rate decreases with increasing code distance at fixed physical error rate, we fit $\epsilon(d)\propto\Lambda^{-d/2}$, where the error suppression factor $\Lambda$ gives the reduction in $\epsilon$ when $d$ increases by two.

Published decoder benchmarks differ in their circuits, hardware, and timing conventions~\cite{wang2026parallelbp,markidis2026gpu}. We therefore restrict the accuracy and runtime comparisons in Fig.~\ref{fig:landscape}(a--d) to decoders that we evaluate on the same test shots and benchmark on our hardware. To compare GSMD with a high-accuracy offline decoder across all three code families, we use the GPU implementation of TCBP-JOBS~\cite{tcbpjobs2026}. For the surface and bivariate bicycle codes, we also compare with Relay-BP~\cite{relaybp2025}, which was designed for real-time decoding. We run Relay-BP on a GPU using a sliding window (SW Relay-BP) so that both streaming decoders can process syndrome measurements as they arrive [Fig.~\ref{fig:landscape}(a,d,f)]. For the surface code, we additionally compare with MWPM~\cite{pymatching2}, correlated matching~\cite{fowler2013}, and belief matching~\cite{beliefmatching2023}. For the color codes and the $[[72,12,6]]$ bivariate bicycle code, we include Tesseract~\cite{tesseract2025}, which accounts for fault mechanisms involving more than two detectors. The superdense color-code circuit also allows a comparison with Chromobius~\cite{chromobius2023}, which requires each detector to be assigned a color and a measurement basis. For both bivariate bicycle codes, we also benchmark belief propagation with localized statistics decoding (BP+LSD)~\cite{bplsd2025}. For the $[[72,12,6]]$ code, we benchmark belief propagation with ordered statistics decoding (BP+OSD)~\cite{panteleev2021,roffe2020}. Appendix~\ref{app:stats} describes the reference decoders and their configurations.

For GSMD, the filled markers in Fig.~\ref{fig:landscape}(a--d) show the mean logical error rate from full-shot decoding and the streaming time per round of a single model. We benchmark each decoder on one NVIDIA Grace CPU core or one NVIDIA GB200 GPU, according to the hardware for which its implementation was written. Specifically, MWPM, correlated matching, belief matching, Chromobius, Tesseract, BP+LSD, and BP+OSD run on CPU, while TCBP-JOBS, SW Relay-BP, and GSMD run on GPU (Appendix~\ref{app:reference_decoders}). For one block, we divide the mean decoding time per shot by $R=120$ to obtain the time per physical round $t_{\mathrm{cycle}}$ [Fig.~\ref{fig:landscape}(a--d)]. Offline timings exclude measurement latency. For up to $B=64$ blocks decoded concurrently (Sec.~\ref{sec:gpu_exec}), Fig.~\ref{fig:landscape}(e) shows the mean time per block per round. Likewise, for both bivariate bicycle codes, the figure shows the mean time per logical qubit per round. Figure~\ref{fig:landscape}(f) shows the median and 99th percentile of the decoder latency $t_{\mathrm{dec}}$. Both decoders process the detector outcomes in chronological order, with all measurements available in host memory from the start. For GSMD, we start the clock just before processing the final chunk and stop it when the CPU receives the logical prediction. This includes any wait for earlier GPU work. For SW Relay-BP, we time the final window call and exclude subsequent processing on the host. Both measurements exclude qubit readout and feedback. Appendices~\ref{app:stats} and~\ref{app:gpu_perf} describe the timing procedures.

\subsection{Simulated accuracy and streaming runtime}
\label{sec:sim}

Using the same neural architecture across three distinct code families, GSMD achieves lower logical error rates than several decoders tailored to individual codes and decodes faster per round than every GPU reference decoder on all $14$ simulated circuits with a GPU comparison [Fig.~\ref{fig:landscape}(a--d)]. For a single block on one NVIDIA GB200 GPU, GSMD takes $3.94$ to $18.34~\mu\mathrm{s}$ per round across all $15$ simulated circuits. On the surface code at $d=5,7,9,11$, GSMD decodes $92\times$ to $126\times$ faster than SW Relay-BP with a $47\%$ to $93\%$ lower mean logical error rate. Even when we count only incorrect predictions, regardless of convergence, GSMD's mean error rate remains $47\%$ to $74\%$ lower. Offline TCBP-JOBS uses belief propagation to guide a search for combinations of faults consistent with the syndrome~\cite{tcbpjobs2026}. By predicting logical flips directly from detection events, GSMD avoids this search and decodes $2.8\times$ to $90.2\times$ faster than TCBP-JOBS at higher logical error rates (Tables~\ref{tab:baselines}, \ref{tab:sim} and~\ref{tab:latency}). For GSMD, we report the mean and sample standard deviation of the full-shot logical error rate per round over three fixed random seeds, except at surface-code distance $11$, where we average over the two models that converged (Appendix~\ref{app:training}). We measure streaming times using a single random seed throughout (Table~\ref{tab:latency}).

\emph{Surface code.} GSMD's mean logical error rate decreases by a factor of $92$ as the distance increases from $3$ to $9$ at $p=0.0015$. Despite a tenfold increase in the number of detectors per shot, the decoding time per round less than doubles, in part because the GPU can process many of the additional detection events in parallel [Fig.~\ref{fig:landscape}(a)]. With more events per chunk, the cost of loading the model weights per event also decreases. GSMD outperforms standard MWPM at all five distances and belief matching through $d=9$. We note that standard MWPM treats errors on distinct edges of the matching graph as independent~\cite{pymatching2}. A single $Y$ error, however, has both an $X$ and a $Z$ component. If the first matching pass identifies the $X$ component, correlated matching assigns a higher probability to a $Z$ error on the same qubit before repeating the matching. This information becomes particularly valuable at larger distances, where more physical errors are needed to cause a logical failure. Under depolarizing noise and perfect syndrome measurements, these larger error patterns are more likely to contain $Y$ errors that help resolve ambiguities in the matching~\cite{fowler2013}. Compared with correlated matching, GSMD's mean logical error rate is $12\%$ lower at $d=7$ and $17\%$ higher at $d=9$. Over $d=3$ to $11$, the fitted logical error rate decreases by a factor of $5.40\times$ for correlated matching and $3.96$ for GSMD with each increase in distance by two [Fig.~\ref{fig:main}(a)]. From $d=9$ to $d=11$, however, GSMD more than halves its mean logical error rate while increasing its decoding time per round by only $20\%$, compared with $82\%$ for correlated matching. At $d=11$, GSMD already decodes $1.59\times$ faster than correlated matching, and the slower increase in decoding time suggests an even greater advantage at larger distances [Fig.~\ref{fig:landscape}(a)]. We emphasize that, as the distance increases, GSMD must encode more detection events in a recurrent state of fixed size. This may limit how well it retains correlations between events and necessitate models with more intensive attention mechanisms (see Sec. \ref{sec:discussion}).

\emph{Rotating-basis color code.} GSMD decodes faster than all reference decoders at every distance tested. From $d=5$ to $d=11$, GSMD reduces its mean logical error rate by a factor of $6.4$ while increasing its decoding time per round by only $67\%$. Our offline reference is Tesseract, a most-likely error decoder previously used as a near-optimal benchmark for Bell-flagged color codes through $d=7$~\cite{alphaqubit2}. At $d=11$, GSMD on one GPU decodes approximately $6{,}000$ times faster than Tesseract on one CPU core at $6.9$ times its logical error rate [Fig.~\ref{fig:landscape}(b)]. Over $d=5$ to $11$, the fitted suppression factors are $1.85$ for GSMD and $3.35$ for Tesseract [Fig.~\ref{fig:main}(c)]. The ratio of their logical error rates therefore roughly doubles with every increase in distance by two. Tesseract~\cite{tesseract2025} searches for a combination of faults that reproduces the observed detection events. For faults that flip more than four detectors, Tesseract can consider the entire pattern. GSMD uses these faults to estimate logical-flip probabilities without explicitly matching the full pattern (Appendix~\ref{app:features}). Over the same distance range, Tesseract's decoding time per round increases by a factor of $17$, illustrating the computational challenge of accurate color-code decoding at larger distances.

\emph{Superdense color code.} GSMD achieves mean logical error rates $67\%$ to $85\%$ below those of Chromobius at $d=5,7,9,11$ [Fig.~\ref{fig:main}(b)]. A single error on a data qubit in the bulk can trigger three detectors, one of each color. Chromobius~\cite{chromobius2023} maps such an error to three edges in a matching graph. GSMD can represent the same pattern as a single hyperedge and check whether all three detectors fired. This may help GSMD identify events with a common cause without explicit color or basis labels. We again compare with Tesseract, the offline decoder used as a near-optimal benchmark in the AlphaQubit~2 study~\cite{alphaqubit2}. At $d=11$, GSMD's mean logical error rate is $1.50$ times that of Tesseract, while GSMD on one GPU decodes approximately $15{,}000$ times faster than Tesseract on one CPU core. GSMD decodes $7.0$ times faster than TCBP-JOBS at $d=5$ and $90.2$ times faster at $d=11$, while the ratio of their logical error rates increases from $1.15$ to $18.6$ [Fig.~\ref{fig:landscape}(c) and Table~\ref{tab:latency}]. At $d=11$, both offline decoders exceed the $1~\mathrm{ms}$ syndrome cycle assumed in Fig.~\ref{fig:landscape}(c), which would cause a growing backlog and delay subsequent logical decisions. Appendix~\ref{app:timing} describes differences between single-block and batched predictions.

\emph{Bivariate bicycle codes.} GSMD decodes the $[[72,12,6]]$ code $83$ times faster than SW Relay-BP and the $[[144,12,12]]$ code $58$ times faster. While GSMD takes less than $19~\mu\mathrm{s}$ per round on both codes, SW Relay-BP takes $0.93$ and $1.07~\mathrm{ms}$, respectively, exceeding the assumed $1~\mathrm{ms}$ syndrome cycle on the larger code [Fig.~\ref{fig:landscape}(d)]. Both bivariate bicycle codes encode twelve logical qubits. To predict the corresponding logical observables, GSMD processes an average of $487$ detection events per shot on the smaller code and $973$ on the larger code at $p=0.001$ (Table~\ref{tab:codes}). Since the GPU processes many of these event tokens in parallel, the decoding time per round increases by only $64\%$ [Fig.~\ref{fig:landscape}(d) and Table~\ref{tab:latency}]. Doubling the code distance reduces GSMD's mean logical error rate per block per round by $35.5\%$. SW Relay-BP benefits more strongly from the increased distance. GSMD's mean error rate is $37\%$ higher than that of SW Relay-BP on the smaller code and about $92$ times as high on the larger one. All seven failures in $100{,}000$ shots on the larger code arise from nonconvergence of SW Relay-BP. Five of those seven predictions are incorrect. All converged predictions are correct. The small number of failures limits the precision of the ratio (Tables~\ref{tab:baselines} and~\ref{tab:sim}). On the larger code, GSMD must encode nearly twice as many detection events in a recurrent state of the same size. This may limit how well it retains correlations between events, as discussed for the surface code.

\emph{Concurrent decoding.} Across all $15$ simulated circuits, the decoding time per block per round decreases as we process more independent blocks concurrently on a single GPU, reaching its lowest measured value at $64$ blocks, the largest number tested. For the surface code, decoding $64$ blocks concurrently increases throughput by a factor of $12.9$ at $d=3$ and $3.9$ at $d=11$ relative to a single block in the same batched implementation [Fig.~\ref{fig:landscape}(e)]. At small distances, individual chunks contain few detection events. Combining independent blocks gives the GPU more work to perform in parallel. At larger distances, each block already supplies more tokens, which may explain the smaller gain from batching. For either bicycle code, $64$ blocks encode $768$ logical qubits. The amortized time per logical qubit per round is $0.24~\mu\mathrm{s}$ for $[[72,12,6]]$ and $0.46~\mu\mathrm{s}$ for $[[144,12,12]]$ (Table~\ref{tab:latency}). Since these memory experiments require no exchange of information between code blocks, additional blocks can be distributed across multiple GPUs.

\emph{Decoder latency.} A conditional operation must wait for the logical prediction for the relevant code block. We therefore measure decoder latency by replaying the detector outcomes from host memory, timing the final chunk for GSMD and the final window for SW Relay-BP. For the distance-9 surface code, SW Relay-BP has a slightly shorter median latency than GSMD, $0.61$ compared with $0.77~\mathrm{ms}$, yet its 99th percentile is dramatically longer at $36.3~\mathrm{ms}$ compared with $0.82~\mathrm{ms}$ for GSMD [Fig.~\ref{fig:landscape}(f)]. Furthermore, the two decoders differ in how much work a given shot requires. In each window, SW Relay-BP iterates until it finds a correction consistent with the syndrome or reaches its iteration limit~\cite{relaybp2025}. In GSMD the number of events varies between shots, but each token passes through the same number of recurrent layers. This difference may help explain the narrower spread in latency for GSMD, with the 99th percentile exceeding the median by at most $13.2\%$ across all simulated circuits.

In a quantum processor, syndrome measurements continue to arrive independently of whether the decoder has finished processing earlier measurements. If the decoder cannot keep pace, unprocessed measurements accumulate and delay subsequent logical decisions. We therefore vary the syndrome arrival rate and monitor the resulting decoding delay. Across the $15$ simulated circuits, the highest arrival rates satisfying the backlog criteria of Appendix~\ref{app:timing} range from $52.6$ to $250~\mathrm{kHz}$ (Table~\ref{tab:latency}). Figure~\ref{fig:latency}(d) shows the delay for three circuits.

% \emph{Generalization to longer experiments.} Moved to Appendix~\ref{app:length}, before the ablations.

\subsection{Experimental hardware results}
\label{sec:real}

We next investigate how well GSMD decodes surface-code memories under experimental noise. We use data from experiments performed on Google's Sycamore~\cite{sycamore2023} and Willow~\cite{willow2024} superconducting quantum processors, covering distances $d=3,5$ and $d=3,5,7$, respectively. Since independently trained models can make errors on different shots, we extend the single-model evaluation of Sec.~\ref{sec:sim} to ensembles. For each processor, code distance, and measurement basis, we combine three models with the same architecture trained with different random seeds. For each shot, we average their logits and predict a logical flip if the mean is positive.\par We use disjoint sets of experimental shots for fine-tuning, model selection, and testing (Appendix~\ref{app:device_training}). The datasets include the reference decoders' predictions, allowing us to compare accuracy on the same test shots. The most accurate references are tensor network decoding on Sycamore and Libra~\cite{libra2024} on Willow, both run offline in these experiments. Since we do not have the original implementations to benchmark on the same hardware, we report decoding times only for GSMD on the distance-7 Willow data (Table~\ref{tab:latency}). We extract the logical error rate per round from an unweighted fit to the log fidelity over all experiment lengths (Appendix~\ref{app:experimental_data}).

\emph{Sycamore.} Each GSMD model individually outperforms all four reference decoders at $d=3$ in both measurement bases and at $d=5$ in the $X$-basis [Fig.~\ref{fig:real}(a)]. In these comparisons, the ensemble reduces the fitted logical error rate by up to $5.8\%$ relative to tensor network decoding, but by less than $1\%$ relative to the best individual model. At $d=5$ in the $Z$-basis, the ensemble and tensor network decoding give nearly identical fitted rates, and their ordering depends on the experiment lengths included in the fit (Tables~\ref{tab:sycamore} and~\ref{tab:hw_diag}).

\emph{Willow.} The GSMD ensemble outperforms all supplied decoders at $d=3$ and retains its advantage over Harmony~\cite{harmony2024} and correlated matching at larger distances [Fig.~\ref{fig:real}(b)]. At $d=5$ in the $X$-basis, all three individual GSMD models have higher fitted error rates than Libra, yet averaging their logits reverses the ranking. At $d=7$ in the same basis, averaging narrows the gap to Libra from $6.7\%$ for the best individual model to $0.8\%$ for the ensemble. In the $Z$-basis, Libra remains more accurate at both distances (Table~\ref{tab:willow}).

\emph{Ensemble decoding.} We finally quantify how combining three models affects decoding accuracy and computational cost. The ensemble achieves a lower logical error rate than any of its members in all ten unweighted fits (Table~\ref{tab:hw_diag}). On Willow at $d=7$ in the $X$-basis, the three models have similar error rates but make different mistakes. At all $13$ experiment lengths, the ensemble makes fewer errors than any of its three members. Conversely, in the $Z$-basis, one model is substantially more accurate than the other two such that averaging the logits corrects some of this model's errors but introduces new ones. As such, the ensemble's fitted rate is $18.7\%$ below the mean individual rate but less than $0.1\%$ below that of the best model. To remedy this limitation in future implementations, larger candidate pools of models can be prepared with the ensemble model consisting of only the top performers.

To quantify the additional computational cost of ensemble decoding, we focus on the largest code distance and longest experiments in our experimental datasets, namely the $250$-round Willow experiments at $d=7$. At $W=80$, these experiments span four consecutive chunks. The fitted rates above use full-shot predictions. To measure streaming performance, we replay the recorded detector outcomes on one NVIDIA GB200 GPU. We extract the features once per chunk and share them across the three models, which run on separate GPU streams. With this implementation, the ensemble averages $18.07$ to $18.38~\mu\mathrm{s}$ per round, only $1.83$ times the single-model decoding time in both bases (Table~\ref{tab:latency}).

\section{Discussion}
\label{sec:discussion}

We have introduced GSMD, a single neural network architecture for real-time quantum error correction on GPUs that has strong performance on distinct code families. We use the same sparse implementation for surface, color, and bivariate bicycle codes, training separate models for each code and distance. GSMD achieves the shortest decoding time per round in every matched GPU comparison, with speedups of up to $90\times$ over the more accurate offline decoder TCBP-JOBS. On the surface code, GSMD decodes approximately 100 times faster than SW Relay-BP while reducing the mean logical error rate by $47\%$ to $93\%$. After fine-tuning on experimental data, GSMD is also competitive with tensor network decoding on Sycamore and Libra on Willow (Sec.~\ref{sec:real}).

The benefits of explicitly accounting for correlations between detection events become particularly apparent at larger code distances. On the rotating-basis color code, adding features derived from three- and four-detector matches yields no statistically significant improvement at $d=5$, but reduces the mean logical error rate by $22\%$ at $d=11$. On the $[[72,12,6]]$ bivariate bicycle code, the corresponding reduction is $14\%$ (Appendix~\ref{sec:ablation}). These results illustrate the importance of evaluating decoder architectures beyond small code distances. On both the surface and rotating-basis color codes, GSMD's logical error rate continues to decrease with increasing distance. While some reference decoders achieve stronger error suppression, their decoding times grow more rapidly.

We emphasize that the practical value of a common decoder architecture extends beyond the convenience of developing a single implementation. As quantum hardware and error-correcting codes evolve, experimental groups can evaluate new codes and syndrome extraction circuits without redesigning the decoder. GSMD reduces the inductive bias of hand-crafted architectures by learning code-structure specific rules in a data-driven approach. A common architecture also makes comparisons between codes more direct. During operation, the code and hardware determine how soon each prediction is needed. GSMD's predictable decoder latency is particularly valuable for conditional operations, where an occasional slow prediction can delay the computation. For high-rate quantum LDPC codes, which can substantially reduce the number of physical qubits required per logical qubit~\cite{bravyi2024}, GSMD further distributes the computational cost of decoding across the logical qubits within each block. Combined with parallel decoding of independent blocks, this brings the amortized decoding time below half a microsecond per logical qubit per round on both bivariate bicycle codes studied here.

Several future research directions are supported by the contributions of this work. At a syndrome arrival rate of $1~\mathrm{MHz}$, a backlog developed in every single-block test (Appendix~\ref{app:timing}). To sustain this rate, we could process consecutive chunks in parallel by predicting their initial recurrent states and reconciling the states afterward, in the spirit of parallel-window decoding~\cite{skoric2023,tan2023,sodhaniHighThroughputGPUDecoding2026}. At larger code distances, supplementing GSMD's fixed-size recurrent state with greater than linear attention may help preserve correlations between detection events without incurring the quadratic cost of full self-attention. Supplementing the approximate DEMs and limited experimental data used in this work, fast sampling algorithms for exact quantum noise could provide more realistic simulated datasets for benchmarking and fine-tuning \cite{patti2025,patti2026,follet2026}. Additional token features could carry soft measurement outcomes and information about leakage~\cite{alphaqubit2024} or atom loss~\cite{chen2026loss,liang2026streaming}. Finally, for use cases with strict latency requirements, quantized versions of GSMD on FPGAs would complement the GPU implementation ~\cite{chey2026recurrent,jinScalingClassicalHardware2026,yang2026}.

\begin{acknowledgments}
We thank Kirk Watrous, Vassilios Pantazopoulos, and Tao Song of the
NVIDIA Accelerated Quantum Research Center (NVAQC) for arranging access
to the GB200 cluster used to train and benchmark our decoder.
We acknowledge the use of OpenAI Codex and Devin in preparing this manuscript. The authors reviewed and validated all resulting technical content and retain responsibility for the scientific claims and final manuscript.
\end{acknowledgments}

\bibliography{refs}

\FloatBarrier
\appendix
\setcounter{figure}{0}
\setcounter{table}{0}
\renewcommand{\thefigure}{S\arabic{figure}}
\renewcommand{\thetable}{S\arabic{table}}
\renewcommand{\theHfigure}{supplement.\arabic{figure}}
\renewcommand{\theHtable}{supplement.\arabic{table}}

\section{Decoder architecture}
\label{app:features}

\subsection{From detector coordinates to time slices}

The $T$ distinct detector times define the time slices $t=0,\ldots,T-1$ in chronological order. To assign the spatial indices $s=0,\ldots,S-1$, we round the spatial coordinates to six decimal places and sort the distinct tuples lexicographically. Each pair $(t,s)$ identifies at most one detector.

For bivariate bicycle codes, $s$ indexes the tuples $(x,y,q)$, where $q=0$ denotes an $X$ check and $q=1$ a $Z$ check. For the superdense color code, we discard the color and basis annotation before indexing. Some Willow detectors have several coordinate triples. The last triple supplies $x$ and $y$, while the largest time coordinate determines the slice. In all circuits, only $x$ and $y$ enter the token as coordinate features. We rescale each axis linearly to $[-0.5,0.5]$ and set constant or absent coordinates to zero.

The surface, superdense color and bivariate bicycle circuits have $T=R+1$ time slices, including readout. In the rotating-basis color circuit, the first detectors compare measurements from the first two rounds, giving $T=R$ time slices in total. The time normalization defined in Sec.~\ref{sec:features} also applies to the end token $\mathsf{E}$.

To determine the temporal period $P$, we compare the fault patterns in the decomposed DEM of a $20$-round circuit at $p=0.001$. Each detector contributes one pattern to its time slice for every fault component that involves it. Each pattern specifies the detector's spatial index, the spatial indices and time offsets of the other detectors in the component, and whether the component flips an odd number of logical observables. The set of patterns for each slice omits the fault probabilities.

After omitting the first and last four slices, we choose the smallest $P\in\{1,\ldots,6\}$ for which these sets repeat every $P$ slices. At least $2P+1$ interior slices must remain. For experimental data or if no period qualifies, we set $P=1$.

\subsection{Fault probabilities and correlations}

For simulated circuits, the neighbor and hyperedge features in Table~\ref{tab:features} come from the decomposed and undecomposed DEMs, respectively. For each experimental circuit, both tables use the same fitted DEM. On Sycamore, we use the fit to even-indexed shots and on Willow the DEM supplied for correlated matching with the optimized prior. For the neighbor table, we split each instruction at its component separators. The hyperedge table uses the full mechanism, with repeated detector and logical targets combined modulo two.

\begin{table*}[tp]
\caption{Input features of a detection event at $(t,s)$. The first $15+\kpe$ columns form the base input. Offsets below the horizontal rule start at column $15+\kpe$. There are eight additional features for one logical observable and another $2k$ columns when $k>1$. Here $w$ is the normalized weight of one retained pattern and $p_{\mathrm{obs}}$ its logical-flip fraction. The boundary weight $w_{\mathrm{bdry,obs}}$ accounts for single-detector faults. A subscript $j=0,\ldots,k-1$ on either $p_{\mathrm{obs}}$ or $w_{\mathrm{bdry,obs}}$ identifies the logical observable $L_j$. For the end token $\mathsf E$ only the normalized time and the readout indicator can be nonzero.}
\label{tab:features}
% AUTO-GENERATED by sparse-mamba-paper/scripts/render_tables.py from data/ -- DO NOT EDIT BY HAND.
\begin{ruledtabular}
\begin{tabular}{llp{0.50\textwidth}}
index & name & definition \\
\colrule
0 & \texttt{t\_norm} & $\min(t / (T_{\mathrm{train}} - 1),\, 1)$ with fixed training slice count $T_{\mathrm{train}}$ \\
1, 2 & \texttt{coordinates} & Normalized detector $(x, y)$ coordinates ($0$ if absent) \\
3 & \texttt{first\_slice} & Spatial detector $s$ exists in time slice $0$ \\
4 & \texttt{is\_boundary} & Whether a weight-$1$ boundary fault touches $(t \bmod P, s)$ \\
5 & \texttt{boundary\_w} & Normalized weight-$1$ boundary probability at $(t \bmod P, s)$ \\
6 & \texttt{degree\_norm} & Normalized neighbor count at $(t \bmod P, s)$ \\
7 & \texttt{pmass\_norm} & Normalized total fault probability touching $(t \bmod P, s)$ \\
8 & \texttt{nbr\_fired\_frac} & Fraction of causal ($\Delta t \le 0$) decomposed neighbors that fired \\
9 & \texttt{prev\_round\_self} & Same spatial detector $s$ fired at time slice $t - 1$ \\
10 & \texttt{next\_round\_self} & Always $0$ in streaming mode ($\Delta t > 0$ masked) \\
11 & \texttt{measurement\_parity} & Cumulative XOR parity of $s$ up to time slice $t$ \\
12, 13 & \texttt{phase\_sin\_cos} & $\sin(2\pi(t \bmod P)/P)$, $\cos(2\pi(t \bmod P)/P)$ ($(0, 1)$ when $P = 1$) \\
14 & \texttt{is\_readout\_slice} & $1$ on final data-qubit readout slice (and on $\mathsf{E}$), else $0$ \\
$15$--$15{+}\kpe{-}1$ & \texttt{laplacian\_pe} & Next $\kpe$ normalized-Laplacian eigenvectors of spatial neighbor graph after discarding the first \\
\colrule
$+0$ (after PE) & \texttt{obs\_flip\_prob} & Static probability share of undecomposed faults at $(t \bmod P, s)$ flipping any logical \\
$+1$ & \texttt{fired\_two\_rounds\_ago} & Binary flag: same spatial detector $s$ also fired at $t - 2$ ($0$ if $t < 2$) \\
$+2$ & \texttt{same\_round\_neighbor\_fraction} & Fired fraction of same-slice ($\Delta t = 0$) decomposed neighbors \\
$+3$ & \texttt{past\_round\_neighbor\_fraction} & Fired fraction of valid past-slice ($\Delta t < 0$) decomposed neighbors \\
$+4$ & \texttt{completed\_pair\_log\_weight} & $\log(1 + \sum w)$ over completed top-$10$ causal weight-$2$ faults ending at $(t, s)$ \\
$+5$ & \texttt{completed\_hyperedge\_log\_weight} & $\log(1 + \sum w)$ over completed top-$24$ causal weight-$3$--$4$ faults ending at $(t, s)$ \\
$+6$ & \texttt{obs\_flip\_log\_weight} & $\log(1 + w_{\mathrm{bdry,obs}} + \sum_{\mathrm{completed}} w\,p_{\mathrm{obs}})$ over weight-$1$--$4$ faults ending at $(t, s)$ \\
$+7$ & \texttt{max\_hyperedge\_fill\_fraction} & Maximum fired-partner fraction across in-bounds weight-$3$--$4$ faults ending at $(t, s)$ \\
$+8$ to $+7{+}k$ ($k>1$) & \texttt{obs\_flip\_prob\_vec} & Per-logical static probability share ($k$ columns for $L_0, \ldots, L_{k-1}$) \\
$+8{+}k$ to $+7{+}2k$ ($k>1$) & \texttt{obs\_flip\_log\_weight\_vec} & Per-logical $\log(1 + w_{\mathrm{bdry,obs},j} + \sum_{\mathrm{completed}} w\,p_{\mathrm{obs},j})$ ($k$ columns for $L_0, \ldots, L_{k-1}$) \\
\end{tabular}
\end{ruledtabular}

\end{table*}

\emph{Neighbor table.} Two distinct detectors are neighbors if they belong to the same fault component. Each neighbor is specified by its spatial index $s'$ and time offset $\Delta t$. For each detector, we sum the probabilities of all components involving it. Single-detector components also determine the boundary probability. For two independent components with probabilities $u$ and $v$, the probability that exactly one occurs is $u+v-2uv$. The same rule applies successively to additional components.

At each phase and position $(t\bmod P,s)$, we average the probability sum, boundary probability and number of distinct neighbors over all occurrences. Each quantity is divided by its maximum over the table. To compute the fractions of neighbors that fired, we count each distinct pair $(s',\Delta t)$ satisfying $0\leq t+\Delta t\leq t$ once. An empty set contributes zero.

\emph{Hyperedge table.} The static logical-flip fractions in Sec.~\ref{sec:features} include mechanisms of all sizes. Only the patterns matched against detection events are limited to four detectors.

For a mechanism flipping two to four detectors, we store its pattern at each affected detector in the latest slice of the pattern. Mechanisms with the same phase, spatial index and sorted list of pairs $(s',\Delta t)$ for the other detectors form a group. Before normalization, the group weight is the mean of their probabilities. The fraction $p_{\mathrm{obs}}$ is the share of the group's total probability due to mechanisms that flip at least one logical observable. Each mechanism counts once, even if it flips several observables. The corresponding fraction for observable $j$ is $p_{\mathrm{obs},j}$.

At each phase and position, we retain up to ten pairs and $24$ patterns of three or four detectors with the largest weights, breaking ties in order of first occurrence. To obtain $w$, we divide each weight by the largest retained weight across all phases and positions. Pairs and larger patterns use separate maxima. A pattern contributes only if $t+\Delta t\geq 0$ for every other detector in the pattern. For each such pattern of three or four detectors, we compute the fraction of the other detectors that fired. The token includes the largest of these fractions.

For single-detector faults that flip at least one logical observable, we sum their probabilities at each detector and average over all occurrences of each phase and position. Dividing by the largest such average gives the boundary weight $w_{\mathrm{bdry,obs}}$. The weights $w_{\mathrm{bdry,obs},j}$ for individual observables use the same scale. An all-zero table remains zero after normalization.

\emph{PE.} The PE uses the eigenvectors of the normalized graph Laplacian $I-D^{-1/2}AD^{-1/2}$~\cite{dwivedi2023}. Here $I$ is the $S\times S$ identity matrix. For $s\ne s'$, $A_{ss'}$ sums the probabilities of components connecting the two positions across all slices and offsets. We set $A_{ss}=0$ and define the diagonal degree matrix by $D_{ss}=\sum_{s'}A_{ss'}$, with $D_{ss}^{-1/2}=0$ for isolated positions.

We diagonalize the Laplacian in double precision, discard one eigenvector of lowest eigenvalue and retain the next $\kpe$ in ascending order, padding with zeros if needed. Each vector is scaled by $\sqrt{S}$ and oriented so that its largest entry in absolute value is positive. This fixes the sign but leaves the basis within a degenerate eigenspace undetermined. During training, each eigenvector receives an independent random sign per shot, shared by all tokens in that shot.

\subsection{Embedding, recurrent layers and readout}
\label{app:readout}

\emph{Embedding.} A token contains $23+\kpe$ features for a single logical observable. For the bivariate bicycle codes, $\kpe=8$ and $k=12$ give $55$ features. The embedder maps the two groups in Table~\ref{tab:features} separately to vectors of width $\dmodel$. Only the first projection includes a bias. The sum of the two vectors passes through LayerNorm, GELU, an affine map of width $\dmodel$ and RMSNorm, in that order.

All models in the main benchmarks use $\dmodel=512$ without dropout. The simulated surface codes use four Graph Mamba layers. Both color circuits, the bivariate bicycle codes and the Sycamore and Willow experiments use six.

\emph{Graph Mamba layers.} Each scan in Fig.~\ref{fig:model}(c) uses a separate Mamba-3 block~\cite{mamba3}. We use the single-input single-output implementation in \texttt{mamba-ssm}~2.3.2.post1 with state dimension $64$, expansion factor two, $16$ heads of width $64$, one group of input and output state projections and $16$ rotary angles.

For each token, let $\mathbf u$ denote the sum of the layer input and the two scan outputs in the original token order, and let $\mathbf z=\operatorname{RMSNorm}(\mathbf u)$. The layer output is
\begin{equation}
 \mathbf y=\mathbf u+A_2\bigl(\operatorname{GELU}(A_1(\mathbf z))\bigr)
 \odot \sigma\bigl(A_g(\mathbf z)\bigr).
 \label{eq:gated_dense}
\end{equation}
The affine map $A_1$ increases the width from $\dmodel$ to $5\dmodel$ and $A_2$ reduces it back to $\dmodel$. The affine map $A_g$ preserves the width $\dmodel$. Applying the sigmoid $\sigma$ to its output gives one gate per component, and $\odot$ denotes elementwise multiplication. In each RMSNorm outside the Mamba-3 blocks, we add $10^{-8}$ to the mean square before taking the square root.

\emph{Readout.} The running mean of the output vectors of the final layer excludes padding and includes the end token $\mathsf E$ at readout. Before the first token arrives, all $k$ logits are set to $-10$. The readout projects the mean to a vector of width $64$ and passes it through eight residual blocks. Each block applies two affine maps of width $64$, each followed by LayerNorm, with GELU after the first normalization. The residual connection adds the input of the block to the resulting vector. A final LayerNorm and affine map give one logit per logical observable.

During training, each layer also has an auxiliary readout that acts on its mean output over the entire shot. Two affine maps with GELU between them reduce the width from $\dmodel$ to $\dmodel/4$ and then to $k$. Including the auxiliary readouts, the four- and six-layer models have approximately $25.6$ and $38.2$ million parameters, respectively. We omit the auxiliary readouts during inference.

\FloatBarrier

\section{Training}
\label{app:training}

\subsection{Training targets}
\label{app:targets}

For a simulated circuit, we compute the label at time slice $t$ from the accumulated Pauli error. To determine this label, we propagate the logical Pauli observable backwards through the remaining noiseless circuit. The label is one if the accumulated Pauli error anticommutes with the resulting operator and zero otherwise.

In the superdense color circuit, the logical observable also includes intermediate measurement outcomes. We therefore add, modulo two, the number of these outcomes flipped through slice $t$. The last syndrome measurements and the data-qubit readout share a measurement layer. In the simulated $Z$-basis experiment, the final data-qubit measurements already contribute to the second-to-last detector time slice. The labels for the last two slices therefore both include readout errors that flip the logical observable.

For simulated training and the first stage of device training, the loss is
\begin{equation}
 \mathcal L=\mathcal L_{\mathrm{all}}+\mathcal L_{\mathrm{final}}+0.1\,\mathcal L_{\mathrm{aux}} .
 \label{eq:train_loss}
\end{equation}
Each term compares the predicted logits with the corresponding binary flip labels using binary cross-entropy, averaged over all shots in a microbatch and all $k$ logical observables. The loss $\mathcal L_{\mathrm{all}}$ also averages over all $T$ time slices, including the final readout and slices without detection events. The term $\mathcal L_{\mathrm{final}}$ compares only the logical prediction at $t=T-1$ with the final labels, giving this logical prediction additional weight. The auxiliary loss $\mathcal L_{\mathrm{aux}}$ compares each auxiliary readout (Appendix~\ref{app:readout}) with the final labels and averages over the $L$ layers.

Microbatches contribute equally during gradient accumulation. In the second and third stages of device training, only the final labels are available, so the loss reduces to $\mathcal L_{\mathrm{final}}+0.1\,\mathcal L_{\mathrm{aux}}$.

\subsection{Simulated memories}
\label{app:sim_training}

\emph{Sampling.} The training circuits initially contain $R=3,5,7,9$ rounds of syndrome extraction. The second interval includes all odd lengths from $3$ to $25$ rounds, and the third adds $30,40,\ldots,120$ rounds. Each of the first two intervals lasts $50{,}000$ updates for the distance-3 surface code, $100{,}000$ for the distance-5 and distance-7 surface codes and both distance-5 color circuits, and $150{,}000$ for the remaining configurations.

All shots in a microbatch share the same physical error rate $p$ and number of rounds $R$. We draw each pair $(p,R)$ with probability proportional to $w_p R$, where $w_p$ is the sampling weight for $p$ in Table~\ref{tab:runs}, and generate fresh shots for that pair. Appendix~\ref{app:stats} describes the circuits and noise models.

At fixed code, distance and length, all training error rates share the same detector tables. We construct them at the middle value of the sorted list of distinct error rates, choosing the higher of the two middle values for a list of even length. This choice is independent of $w_p$. The resulting rates are $0.002$ for the surface code and $0.0015$ for both color circuits and $[[72,12,6]]$. For the paired benchmarks, the detector tables use the physical error rate of the test circuit.

The number of detection events varies from shot to shot. To limit memory use, we estimate the $99.5$th percentile of this count from $5{,}000$ shots at the longest length and highest error rate in each interval. The maximum number of events per training shot is this percentile rounded down plus two, with a minimum of eight and a maximum equal to the number of detectors. If a shot exceeds this limit, the decoder retains the earliest events in token order. One additional position is reserved for the end token $\mathsf E$. Full-shot test evaluation uses all events.

\emph{Optimization.} We use the Lion optimizer~\cite{lion2023}. The implementation follows \texttt{lion-pytorch}~0.2.3 with coefficients $0.9$ for the update direction and $0.99$ for the momentum. Outside the Mamba blocks, we use Xavier uniform initialization with gain $0.5$ for the projection weights and set any associated biases to zero. Training uses \texttt{bfloat16} mixed precision. We clip the accumulated gradient norm at one.

We set the weight-decay coefficient to $10^{-5}$ for the decay group. The implementation groups parameters by name. It excludes names ending in \texttt{.bias} or containing \texttt{norm} or \texttt{scale}, as well as the Mamba time-step biases and skip coefficients. The LayerNorm weights in the embedder and readout have numerical layer names, and \texttt{B\_bias} and \texttt{C\_bias} end in \texttt{\_bias}. We therefore assign these parameters to the weight-decay group. In distributed training of the superdense color codes, we check the Lion momentum every 64 optimizer updates, starting with the first. Before computing the update, we set each momentum component to zero if its magnitude is below $10^{-30}$ and the corresponding gradient is zero.

During the first $1{,}000$ updates, the learning rate increases linearly with a minimum of $1\%$ of its target. The target is $5\times10^{-6}$ for surface and color codes. For the bicycle codes, the rate first reaches $5\times10^{-5}$, stays there until step $5{,}000$ and decreases linearly to $5\times10^{-6}$ by step $10{,}000$. The rate then remains constant until the final cosine decay specified in Table~\ref{tab:runs}. The schedule reaches $10^{-6}$ immediately after the last update.

\begin{table*}[tp]
\caption{Simulated training configurations. We list the width $\dmodel$, layer count $L$, number $\kpe$ of positional features, training batch size $B_{\mathrm{train}}$ in shots per optimizer update, physical error rates $p$ and their sampling weights $w_p$. The last column gives the total number of optimizer updates and the length of the final cosine decay. A batch size of $128\times2$ denotes two accumulated microbatches of $128$ shots. For superdense color at $d=5,7,9,11$, the effective batch of $256$ comprises $64$ shots on each of four GPUs. Continuation steps are included in the total.}
\label{tab:runs}
% AUTO-GENERATED by sparse-mamba-paper/scripts/render_tables.py from data/ -- DO NOT EDIT BY HAND.
\begin{ruledtabular}
\begin{tabular}{lllll}
code & arch ($\dmodel/L/\kpe$, $B_{\mathrm{train}}$) & $p$ ($\times 10^{-3}$) & weights & steps (cooldown) \\
\colrule
surface $d=3$ & $512/4/6$, $256$ & $1, 1.5, 2, 3$ & $1{:}3{:}2{:}1$ & $1.2\mathrm{M}$ ($350\mathrm{k}$; cont.\ from $250\mathrm{k}$) \\
surface $d=5$ & $512/4/8$, $256$ & $1, 1.5, 2, 3$ & $1{:}3{:}2{:}1$ & $2\mathrm{M}$ ($600\mathrm{k}$; cont.\ from $500\mathrm{k}$) \\
surface $d=7$ & $512/4/16$, $256$ & $1, 1.5, 2, 3$ & $1{:}3{:}2{:}1$ & $2.5\mathrm{M}$ ($750\mathrm{k}$; cont.\ from $500\mathrm{k}$) \\
surface $d=9$ & $512/4/16$, $256$ & $1, 1.5, 2, 3$ & $1{:}3{:}2{:}1$ & $4\mathrm{M}$ ($750\mathrm{k}$) \\
surface $d=11$ & $512/4/32$, $128{\times}2$ & $1, 1.5, 2, 3$ & $1{:}3{:}2{:}1$ & $4.5\mathrm{M}$ ($1\mathrm{M}$) \\
\colrule
rot.\ color $d=5$ & $512/6/8$, $256$ & $0.3, 0.5, 1, 1.5, 2, 3$ & $1{:}2{:}3{:}2{:}1{:}1$ & $800\mathrm{k}$ ($250\mathrm{k}$) \\
rot.\ color $d=7$ & $512/6/8$, $256$ & $0.3, 0.5, 1, 1.5, 2, 3$ & $1{:}2{:}3{:}2{:}1{:}1$ & $2.5\mathrm{M}$ ($750\mathrm{k}$) \\
rot.\ color $d=9$ & $512/6/8$, $256$ & $0.3, 0.5, 1, 1.5, 2, 3$ & $1{:}2{:}3{:}2{:}1{:}1$ & $2.5\mathrm{M}$ ($750\mathrm{k}$) \\
rot.\ color $d=11$ & $512/6/8$, $256$ & $0.3, 0.5, 1, 1.5, 2, 3$ & $1{:}2{:}3{:}2{:}1{:}1$ & $3\mathrm{M}$ ($1\mathrm{M}$) \\
\colrule
superdense color $d=5$ & $512/6/8$, $256$ & $0.5, 1, 1.5, 2, 3$ & $1{:}2{:}3{:}2{:}1$ & $1.5\mathrm{M}$ ($450\mathrm{k}$) \\
superdense color $d=7$ & $512/6/8$, $256$ & $0.5, 1, 1.5, 2, 3$ & $1{:}2{:}3{:}2{:}1$ & $2.5\mathrm{M}$ ($750\mathrm{k}$) \\
superdense color $d=9$ & $512/6/8$, $256$ & $0.5, 1, 1.5, 2, 3$ & $1{:}2{:}3{:}2{:}1$ & $2.5\mathrm{M}$ ($750\mathrm{k}$) \\
superdense color $d=11$ & $512/6/8$, $256$ & $0.5, 1, 1.5, 2, 3$ & $1{:}2{:}3{:}2{:}1$ & $3\mathrm{M}$ ($1\mathrm{M}$) \\
\colrule
$[[72,12,6]]$ & $512/6/8$, $128{\times}2$ & $0.5, 1, 1.5, 2$ & $1{:}3{:}2{:}1$ & $3\mathrm{M}$ ($1\mathrm{M}$) \\
$[[144,12,12]]$ & $512/6/8$, $128{\times}2$ & $0.5, 1, 1.5, 2$ & $1{:}3{:}2{:}1$ & $3\mathrm{M}$ ($1\mathrm{M}$) \\
\end{tabular}
\end{ruledtabular}

\end{table*}

\emph{Model weights used for evaluation.} For training seeds~42, 43 and~44, we evaluate the final exponential moving average of the weights, with decay $0.9999$. Training of the distance-3, distance-5 and distance-7 surface codes continued from checkpoints at $250{,}000$, $500{,}000$ and $500{,}000$ updates, respectively, before the scheduled learning-rate decay.

At surface-code distance~11, training became unstable for seeds~43 and~44. Only seed~44 recovered by the end of training. The accuracy table and both sweeps therefore report the mean over the two models that converged (seeds~42 and~44). The single model used for timing (seed~42) has a logical error rate of $5.17\times10^{-6}$ per round at $p=0.0015$ and $R=120$. The six-layer model for the $[[72,12,6]]$ code was chosen during development, so the comparison across code families does not isolate the effect of network depth.

For the superdense color code we use $L=6$, $\kpe=8$ and $64$ shots on each of four GPUs. The rates $(0.5,1,1.5,2,3)\times10^{-3}$ have weights $(1,2,3,2,1)$. For $d=5,7,9,11$ the budgets are $(1.5,2.5,2.5,3)$ million updates, of which the final $(450,750,750,1000)$ thousand use cosine decay. For $[[144,12,12]]$ we use the same batch size, width and depth as for $[[72,12,6]]$, with three million updates and a final decay over one million. For the superdense code at $d=11$, we evaluate the final exponential moving average of the weights for each of seeds~42, 43 and~44.

\subsection{Training on device data}
\label{app:device_training}

Each processor, code distance and measurement basis has its own network. The PE uses $\kpe=8$ eigenvectors at $d=3$ and $\kpe=16$ otherwise. All three stages use the detector tables from the fitted DEM. The projection of the second group of features in Table~\ref{tab:features} starts at zero. At each transition, the next stage starts from the moving-average weights with a new optimizer.

The first two stages use $256$ shots per update, a configured weight-decay coefficient of $10^{-5}$ and a moving-average decay of $0.9999$. For Willow at $d=7$, each optimizer update combines two microbatches of up to $128$ shots in all three stages.

\emph{Stage 1. Circuit simulation.} For each experiment length, we simulate the first patch in the supplied list using \texttt{circuit\_noisy.stim} for Sycamore and \texttt{circuit\_noisy\_si1000.stim} for Willow. In the Willow circuits, a readout error can change a detector outcome or the measured logical bit without changing the Pauli frame. The final and auxiliary losses in the first stage use the logical flip inferred from the Pauli frame. In the second and third stages, we use the logical flips sampled from the fitted DEM and recorded in the experiment, respectively. The first third of training covers the four shortest lengths, the second third the eight shortest and the final third all thirteen. Within each interval, the sampling probability is proportional to the number of rounds $R$.

Training lasts $750{,}000$ updates for Sycamore and $300{,}000$ for Willow. The learning rate rises to $5\times10^{-6}$ over the first $1{,}000$ updates and stays constant until the final $20\%$ of training, when it decreases to $10^{-6}$ by cosine decay.

\emph{Stage 2. Sampling from the fitted DEM.} This stage includes all patches and lengths. We select each experiment with probability proportional to $R$ and draw shots from its fitted DEM. Sycamore training lasts $150{,}000$ updates. Willow training lasts $200{,}000$, $300{,}000$ and $600{,}000$ updates at $d=3,5,7$, respectively. The initial learning rate is $5\times10^{-6}$ for Sycamore and for Willow at $d=3$, and $3\times10^{-6}$ for Willow at $d=5,7$. Cosine decay reduces each rate to one fifth of its initial value.

\emph{Stage 3. Experimental shots.} Each epoch covers the full training split defined in Appendix~\ref{app:stats}. We shuffle the shots within each experiment, divide them into microbatches and shuffle the microbatches across experiments. The last microbatch of each experiment is retained even if it contains fewer than $64$ shots at $d=3$ or $128$ at $d=5,7$.

Fine-tuning lasts six epochs for Willow at $d=3$ and ten for all other configurations. The learning rate decreases from $2\times10^{-6}$ to $2\times10^{-8}$ by cosine decay. The configured weight-decay coefficient is $10^{-4}$ and the moving-average decay is $0.999$.

\emph{Token limits.} For each experiment, we estimate the $99.5$th percentile of the detection event count, using $500$ simulated shots per experiment in the first two stages. The limit depends on the largest estimate among the experiments in each stage. In the first stage, we recompute it for each sampling interval. We round this maximum down, add two positions for detection events and reserve one for $\mathsf E$. The minimum of eight positions applies to this total.

The first estimate of the third-stage token limit included detector outcomes from held-out shots. Restricting the estimate to training shots left every limit unchanged for Sycamore and for Willow at $d=3$. The limits changed for Willow at $d=5,7$, so we repeated fine-tuning from the second-stage checkpoints using only training shots to set the limits.

\emph{Model selection.} For each seed, we select the epoch with the highest validation accuracy across all patches and lengths combined. Ties favor the earlier epoch. The ensembles use seeds~42, 43 and~44 for Sycamore and for Willow at $d=3$, and seeds~52, 53 and~54 for Willow at $d=5$.

For Willow at $d=7$, we rank seeds~42 through~46 by validation accuracy and retain the three highest-ranked models for each basis. Ties favor the earlier epoch, then the lower fitted logical error rate per round on the validation data and finally the smaller seed. The fit gives equal weight to each experiment length. The selected seeds are 44, 45 and~46 in the $X$ basis and 42, 43 and~46 in the $Z$ basis (Table~\ref{tab:hw_diag}). For full-shot evaluation, we average the three logits for each observable in double precision. A positive mean indicates a logical flip.

For Willow at $d=7$, training with seed~42 resumed from saved weights in both bases. Only the $Z$-basis ensemble includes this model. We verified which second-stage weights initialized fine-tuning. The training records indicate which first-stage weights we used, although the file needed to verify this was overwritten. The initial second-stage learning rate was $3\times10^{-6}$ for all five seeds. We selected the Willow models before evaluating them again on the same test shots. For Sycamore, we also evaluated the model trained with seed~42 on the same test shots as the other models. The training, validation and test splits are disjoint. We do not attribute changes in accuracy solely to the token limit.

\emph{Reproducibility.} For the surface, rotating-basis color and bivariate bicycle benchmarks, we derive the Stim sampling seed from the training seed, the optimizer step at which the data loader starts or resumes, the worker index and the batch index within that worker. For the superdense color codes and models trained specifically for the ablation study, we use the training seed, the stage of the training schedule and the batch index across all workers within that stage. The first two stages of device training used no fixed sampling seed. We retain the checkpoint and test-set hashes and the sampling seeds for the parameter sweeps. Small numerical differences can change logical predictions when the logit is close to zero.

\FloatBarrier

\section{Benchmarking and statistical methods}
\label{app:stats}

\subsection{Memory circuits and noise}
\label{app:circuits}

We simulate logical $Z$-basis memories with Stim~1.15.0~\cite{stim2021}. The rotated surface and rotating-basis color circuits use the generators \texttt{surface\_code:rotated\_memory\_z} and \texttt{color\_code:memory\_xyz}, respectively. Table~\ref{tab:codes} compares the circuits at the same physical error rate. In the $[[72,12,6]]$ circuit, for example, $97\%$ of the fault mechanisms flip more than two detectors, yet they account for $56\%$ of the summed fault probabilities.

\begin{table*}[tp]
\caption{Properties of the simulated memory circuits at $R=120$ and $p=0.001$. The parameters $[[n,k,d]]$ give the number of data qubits $n$, the number of encoded logical qubits $k$ and the code distance $d$. We average the number of detection events per shot over $10{,}000$ shots. The next two columns give the fraction of mechanisms in the undecomposed DEM that flip more than two detectors and their fraction of the sum of all mechanism probabilities. The color code uses rotating bases. $P$ denotes the period in time slices.}
\label{tab:codes}
% AUTO-GENERATED by sparse-mamba-paper/scripts/render_tables.py from data/ -- DO NOT EDIT BY HAND.
\begin{ruledtabular}
\begin{tabular}{lllllll}
code & $[[n,k,d]]$ & detectors per round & defects per shot & more than two detectors & probability share & $P$ \\
\colrule
surface $d=5$ & $[[25,1,5]]$ & 24 & 89 & 69\% & 19\% & 1 \\
surface $d=11$ & $[[121,1,11]]$ & 120 & 481 & 73\% & 21\% & 1 \\
color $d=5$ & $[[19,1,5]]$ & 9 & 65 & 89\% & 74\% & 3 \\
color $d=11$ & $[[91,1,11]]$ & 45 & 363 & 95\% & 87\% & 3 \\
bicycle & $[[72,12,6]]$ & 72 & 487 & 97\% & 56\% & 1 \\
bicycle & $[[144,12,12]]$ & 144 & 973 & 98\% & 56\% & 1 \\
\end{tabular}
\end{ruledtabular}

\end{table*}

\emph{Bivariate bicycle codes.} We use the $[[72,12,6]]$ and $[[144,12,12]]$ codes of Bravyi et al.~\cite{bravyi2024}. Let $x$ and $y$ denote cyclic shifts along the two axes of a periodic grid. The grid has dimensions $6\times6$ for $[[72,12,6]]$ and $12\times6$ for $[[144,12,12]]$. The matrices $(A_0,A_1,A_2)=(x^3,y,y^2)$ and $(B_0,B_1,B_2)=(y^3,x,x^2)$ define $A=\sum_{i=0}^2 A_i$ and $B=\sum_{i=0}^2 B_i$ over the binary field. The check matrices are $H_X=[A\, B]$ and $H_Z=[B^\mathsf{T}\, A^\mathsf{T}]$.

A fault can propagate through subsequent gates, so the order of the seven CNOT layers matters. The sequences below list the terms in each layer, with $I$ denoting an idle check. The $Z$ checks use the transposed terms.
\[
\begin{array}{@{}ccl@{}}
[[72,12,6]] & X & (I,A_0,B_2,B_1,B_0,A_1,A_2)\\
            & Z & (A_1,A_2,B_1,B_0,B_2,A_0,I)\\[2pt]
[[144,12,12]] & X & (I,A_1,B_1,B_0,B_2,A_0,A_2)\\
              & Z & (A_0,A_2,B_0,B_1,B_2,A_1,I)
\end{array}
\]
The $X$ ancillas control the CNOT gates and the $Z$ ancillas are targets. At readout, we track twelve independent logical $Z$ observables using low-weight representatives chosen modulo the $Z$ stabilizers.

\emph{Noise.} For the surface, rotating-basis color and bivariate bicycle codes, two-qubit gates are followed by depolarization of strength $p$ and single-qubit Clifford gates by depolarization of strength $p/10$. Reset and measurement errors occur with probabilities $2p$ and $5p$, respectively. Ancilla measurement and reset are separate operations. During each, idle data qubits undergo two successive depolarizing channels of strengths $p/10$ and $2p$. There is no additional idle noise between entangling gates.

For the superdense color code~\cite{chromobius2023}, we use the \texttt{superdense\_color\_code\_Z} generator in \texttt{clorco} from the Chromobius repository (revision \texttt{c407dd3c}), with controlled-$Z$ gates and the SI1000 noise model supplied with that revision. This model includes idle depolarization of strength $p/10$ in every gate layer. At the same $p$, the two color circuits therefore differ in both syndrome extraction and noise.

\emph{Test sets.} At $d=11$, the main comparison and distance fits use $p=0.0015$ for the surface and both color codes. The two additional NV-Fusion measurements in Table~\ref{tab:baselines} use $p=0.002$. The rotating-basis color-code length sweep at $d=11$ uses $p=0.001$ at every length (Appendix~\ref{app:length}).

For each circuit, $p$ and $R$, all decoders in a comparison receive the same test shots. The physical error-rate sweeps use independent test sets. Training shots are generated separately. For the surface code at $d=3,5,7$, we also evaluated earlier checkpoints on the test sets before extending training.

To assess sensitivity to the choice of test shots, we evaluated $24$ models on eight fresh sets of $100{,}000$ shots, one for each surface code at $d=3,5,7,9$ and rotating-basis color code at $d=5,7,9,11$. For every model, the two failure counts differed by at most $1.06$ times the square root of their sum. This check cannot rule out an influence of earlier evaluations on training decisions.

\subsection{Reference decoders}
\label{app:reference_decoders}

Table~\ref{tab:baselines} summarizes the reference measurements on the $15$ simulated test sets at $R=120$ rounds.

\emph{Surface and color codes.} \newtext{PyMatching~\cite{higgottPyMatchingPythonPackage2022} implements MWPM for quantum error correction. The \href{https://nvidia.github.io/cudaq-qec/performance/nv_fusion_latency_user_guide.html}{NV-Fusion implementation} combines Sparse Blossom~\cite{pymatching2} and Fusion Blossom~\cite{wu2023fusion}.} PyMatching~2.3.1 and NV-Fusion use the decomposed DEM. We enable correlations in PyMatching for correlated matching. Belief matching~0.2.0 takes the circuit as input and uses at most $20$ belief-propagation iterations. NV-Fusion in \texttt{cudaq-qec}~0.9.1 runs on one CPU thread with the brickwall strategy. Each leaf block spans all $R+1=121$ time slices for monolithic decoding and $2d$ time slices for fusion. Chromobius~1.1.1 uses the undecomposed DEM of the superdense color circuit.

\emph{Tesseract.} Both versions use the undecomposed DEM, a detector beam of $15$, $20$ detector orders and a priority queue limit of $200{,}000$. Beam climbing is enabled and detector revisits are disabled.

Figure~\ref{fig:landscape} and Table~\ref{tab:baselines} use the November build \texttt{0.1.1.dev20261117025421}. Figure~\ref{fig:main} also uses this build for both color codes. For the paired results in Table~\ref{tab:sim}, we use the August build \texttt{0.1.1.dev20260822020007} for the rotating-basis code at $d=5,7,9$ and the November build at $d=11$ and for all superdense distances. For $[[72,12,6]]$, Fig.~\ref{fig:main} and Table~\ref{tab:sim} use the August build, with $203$ failures compared with $198$ for the November build. At $d=11$ and $p=0.001$ on the rotating-basis color code, the August build gives four failures in $100{,}000$ shots and the November build gives two.

\emph{Bivariate bicycle codes.} The \texttt{ldpc}~2.4.1 implementation uses the undecomposed DEM and parallel minimum-sum updates with a scaling factor of $0.625$ and at most $100$ iterations. If belief propagation fails to converge, we apply localized statistics decoding (BP+LSD)~\cite{bplsd2025} or ordered statistics decoding (BP+OSD). The combination-sweep order is one for BP+LSD on both bicycle codes and ten for BP+OSD on the $[[72,12,6]]$ code.

\emph{GPU decoders.} TCBP-JOBS and Relay-BP use the undecomposed DEM and run in single precision with the \texttt{nv-qldpc-decoder} plugin of \texttt{cudaq-qec}~0.9.1. TCBP-JOBS uses the \texttt{tcbp-jobs-sc} preset, DEM priors, seed~1, ten belief-propagation iterations and ordered statistics method~4.

Relay-BP uses seed~4242, $80$ initial iterations and up to $300$ relay sets, with \texttt{max\_iterations} set to $60$. Decoding stops at the first convergence. The initial relay parameter is $0.125$, its sampling range is $[-0.24,0.66]$ and the clipping limit is $200$.

Window decoding divides a long syndrome history into shorter intervals~\cite{skoric2023,tan2023}. In addition to decoding full shots, we apply Relay-BP to overlapping windows using the \texttt{sliding\_window} plugin. We chose the window parameters on $1{,}000$ separately simulated shots per circuit and fixed them before testing. For surface codes at $d=5,7,9,11$, the window spans $d$ rounds and advances by $2,2,4,5$ rounds, respectively. For the $[[72,12,6]]$ and $[[144,12,12]]$ codes, the windows span $7$ and $13$ rounds and advance by $3$ and $6$ rounds, respectively.

\emph{Failure accounting.} A shot counts as a single failure if any logical prediction is wrong or the solver reports nonconvergence, a timeout or low confidence. The raw count includes only shots with incorrect logical predictions. On the $[[144,12,12]]$ code, sliding-window Relay-BP fails to converge on seven of $100{,}000$ shots. Five of those seven shots also have incorrect logical predictions. The raw count is therefore five and the strict count seven.

For nine CPU comparisons, only the returned logical predictions are available. These comprise four belief matching results at surface-code distances~3 to~9, four Chromobius results, and BP+OSD on the $[[72,12,6]]$ code. The absence of solver status information leaves the nonconvergence rate unknown.

\begin{table*}[p]
\caption{Reference decoders at $R=120$ on one Grace CPU core or one GB200 GPU. FS denotes full-shot and SW sliding-window decoding. Only NV-Fusion uses $p=0.002$ at $d=11$. Subsets use the first $10{,}000$ shots. We extended superdense $d=11$ Tesseract to $100{,}000$ shots for accuracy only. $\epsilon_{\mathrm{strict}}$ includes reported solver failures. Nine CPU comparisons have only logical predictions. Brackets give differing raw and strict counts. The entry ``per-$k$ diff'' marks differences confined to individual qubits. A dash denotes a failure fraction $F\geq 1/2$. At zero failures we report the converted upper $95\%$ Wilson limit. We report mean time per round $t_{\mathrm{cycle}}$ and median and 99th percentile \newtext{decoder latency $t_{\mathrm{dec}}$} for a shot or final window (Appendix~\ref{app:gpu_perf}). The TCBP-JOBS memory limit affects only batching.}
\label{tab:baselines}
% AUTO-GENERATED by sparse-mamba-paper/scripts/render_tables.py from data/ -- DO NOT EDIT BY HAND.
{\scriptsize\renewcommand{\arraystretch}{0.82}\makeatletter\def\@arstrut{\relax\ifmmode\copy\@arstrutbox\else\unhcopy\@arstrutbox\fi}\makeatother
\begin{tabular*}{\textwidth}{@{\extracolsep{\fill}}llllllll}
\toprule
code & $p$ & decoder & hw / mode & shots & $\epsilon_{\mathrm{strict}}$ & $t_{\mathrm{cycle}}$ ($\mu$s) & $t_{\mathrm{dec}}$ $p_{50}/p_{99}$ (ms) \\
\midrule
surface $d=3$ & 0.0015 & PyMatching MWPM & CPU / FS & 100k & $2.20\times10^{-3}$ & $0.150$ & $0.017$ / $0.032$ \\
 &  & Correlated matching & CPU / FS & 100k & $2.21\times10^{-3}$ & $0.306$ & $0.036$ / $0.060$ \\
 &  & Belief matching & CPU / FS & 100k & $1.62\times10^{-3}$ & $249.3$ & $35.3$ / $35.7$ \\
 &  & NV-Fusion (mono) & CPU / FS & 100k & $2.20\times10^{-3}$ & $0.235$ & $0.026$ / $0.047$ \\
 &  & NV-Fusion (fused) & CPU / FS & 100k & $2.20\times10^{-3}$ & $1.946$ & $0.23$ / $0.28$ \\[0.5pt]
surface $d=5$ & 0.0015 & PyMatching MWPM & CPU / FS & 100k & $6.16\times10^{-4}$ & $0.451$ & $0.053$ / $0.083$ \\
 &  & Correlated matching & CPU / FS & 100k & $3.39\times10^{-4}$ & $1.436$ & $0.17$ / $0.24$ \\
 &  & Belief matching & CPU / FS & 100k & $3.43\times10^{-4}$ & $1.23\,\mathrm{ms}$ & $148$ / $150$ \\
 &  & NV-Fusion (mono) & CPU / FS & 100k & $6.16\times10^{-4}$ & $0.641$ & $0.075$ / $0.11$ \\
 &  & NV-Fusion (fused) & CPU / FS & 100k & $6.16\times10^{-4}$ & $2.126$ & $0.25$ / $0.32$ \\
 &  & TCBP-JOBS & GPU / FS & 100k & $2.42\times10^{-4}$ & $22.81$ & $2.55$ / $5.33$ \\
 &  & SW Relay-BP & GPU / SW & 100k & $4.91\times10^{-4}$ [raw 5497/5556] & $446.9$ & $0.29$ / $8.32$ \\
 &  & Relay-BP (full) & GPU / FS & 10k & $4.87\times10^{-3}$ [raw 1859/3455] & $5.00\,\mathrm{ms}$ & $469$ / $1.20\,\mathrm{s}$ \\[0.5pt]
surface $d=7$ & 0.0015 & PyMatching MWPM & CPU / FS & 100k & $1.75\times10^{-4}$ & $1.086$ & $0.13$ / $0.17$ \\
 &  & Correlated matching & CPU / FS & 100k & $6.85\times10^{-5}$ & $3.795$ & $0.45$ / $0.59$ \\
 &  & Belief matching & CPU / FS & 100k & $8.00\times10^{-5}$ & $2.83\,\mathrm{ms}$ & $339$ / $346$ \\
 &  & NV-Fusion (mono) & CPU / FS & 100k & $1.75\times10^{-4}$ & $1.398$ & $0.17$ / $0.23$ \\
 &  & NV-Fusion (fused) & CPU / FS & 100k & $1.75\times10^{-4}$ & $4.281$ & $0.51$ / $0.61$ \\
 &  & TCBP-JOBS & GPU / FS & 100k & $4.15\times10^{-5}$ & $56.77$ & $5.41$ / $22.5$ \\
 &  & SW Relay-BP & GPU / SW & 100k & $1.45\times10^{-4}$ [raw 1385/1714] & $728.5$ & $0.46$ / $9.15$ \\
 &  & Relay-BP (full) & GPU / FS & 10k & \textemdash\ ($F=0.94$) [raw 4507/9357] & $12.6\,\mathrm{ms}$ & $1.55\,\mathrm{s}$ / $1.55\,\mathrm{s}$ \\[0.5pt]
surface $d=9$ & 0.0015 & PyMatching MWPM & CPU / FS & 100k & $4.68\times10^{-5}$ & $2.197$ & $0.26$ / $0.34$ \\
 &  & Correlated matching & CPU / FS & 100k & $1.26\times10^{-5}$ & $7.856$ & $0.94$ / $1.15$ \\
 &  & Belief matching & CPU / FS & 100k & $1.79\times10^{-5}$ & $5.10\,\mathrm{ms}$ & $613$ / $627$ \\
 &  & NV-Fusion (mono) & CPU / FS & 100k & $4.68\times10^{-5}$ & $2.636$ & $0.31$ / $0.41$ \\
 &  & NV-Fusion (fused) & CPU / FS & 100k & $4.68\times10^{-5}$ & $7.457$ & $0.89$ / $1.03$ \\
 &  & TCBP-JOBS & GPU / FS & 100k & $5.75\times10^{-6}$ & $141.2$ & $13.2$ / $58.9$ \\
 &  & SW Relay-BP & GPU / SW & 100k & $8.88\times10^{-5}$ [raw 457/1054] & $808.3$ & $0.61$ / $36.3$ \\[0.5pt]
surface $d=11$ & 0.0015 & PyMatching MWPM & CPU / FS & 100k & $1.24\times10^{-5}$ & $4.051$ & $0.48$ / $0.59$ \\
 &  & Correlated matching & CPU / FS & 100k & $2.50\times10^{-6}$ & $14.31$ & $1.71$ / $2.01$ \\
 &  & Belief matching & CPU / FS & 100k & $4.09\times10^{-6}$ & $7.70\,\mathrm{ms}$ & $923$ / $951$ \\
 &  & TCBP-JOBS & GPU / FS & 100k & $1.17\times10^{-6}$ & $361.1$ & $29.6$ / $148$ \\
 &  & SW Relay-BP & GPU / SW & 100k & $8.54\times10^{-5}$ [raw 269/1015] & $1.14\,\mathrm{ms}$ & $0.99$ / $62.6$ \\[0.5pt]
surface $d=11$ & 0.002 & NV-Fusion (mono) & CPU / FS & 100k & $7.95\times10^{-5}$ & $6.626$ & $0.79$ / $0.99$ \\
 &  & NV-Fusion (fused) & CPU / FS & 100k & $7.94\times10^{-5}$ & $16.85$ & $2.02$ / $2.29$ \\
\midrule
color XYZ $d=5$ & 0.0015 & Tesseract & CPU / FS & 100k & $7.27\times10^{-4}$ & $3.91\,\mathrm{ms}$ & $296$ / $2.47\,\mathrm{s}$ \\
 &  & TCBP-JOBS & GPU / FS & 100k & $7.40\times10^{-4}$ & $18.30$ & $1.99$ / $4.55$ \\
 &  & Relay-BP (full) & GPU / FS & 10k & $3.33\times10^{-3}$ [raw 2385/2756] & $2.31\,\mathrm{ms}$ & $94.2$ / $1.50\,\mathrm{s}$ \\[0.5pt]
color XYZ $d=7$ & 0.0015 & Tesseract & CPU / FS & 100k & $1.57\times10^{-4}$ & $12.6\,\mathrm{ms}$ & $1.10\,\mathrm{s}$ / $4.71\,\mathrm{s}$ \\
 &  & TCBP-JOBS & GPU / FS & 100k & $1.70\times10^{-4}$ & $52.55$ & $5.52$ / $17.7$ \\[0.5pt]
color XYZ $d=9$ & 0.0015 & Tesseract & CPU / FS & 100k & $3.68\times10^{-5}$ & $33.6\,\mathrm{ms}$ & $3.60\,\mathrm{s}$ / $9.34\,\mathrm{s}$ \\
 &  & TCBP-JOBS & GPU / FS & 100k & $4.12\times10^{-5}$ & $115.1$ & $11.5$ / $45.7$ \\[0.5pt]
color XYZ $d=11$ & 0.0015 & Tesseract & CPU / FS & 100k & $2.10\times10^{-5}$ & $66.5\,\mathrm{ms}$ & $8.46\,\mathrm{s}$ / $14.3\,\mathrm{s}$ \\
 &  & TCBP-JOBS & GPU / FS & 100k & $9.26\times10^{-6}$ & $289.7$ & $29.1$ / $124$ \\
\midrule
color SD $d=5$ & 0.0015 & Chromobius & CPU / FS & 100k & $6.54\times10^{-3}$ & $3.746$ & $0.45$ / $0.63$ \\
 &  & Tesseract & CPU / FS & 100k & $1.09\times10^{-3}$ & $17.3\,\mathrm{ms}$ & $1.36\,\mathrm{s}$ / $7.16\,\mathrm{s}$ \\
 &  & TCBP-JOBS & GPU / FS & 100k & $1.13\times10^{-3}$ & $50.39$ & $5.62$ / $16.2$ \\
 &  & Relay-BP (full) & GPU / FS & 10k & \textemdash\ ($F=0.75$) [raw 4062/7470] & $12.8\,\mathrm{ms}$ & $1.95\,\mathrm{s}$ / $1.96\,\mathrm{s}$ \\[0.5pt]
color SD $d=7$ & 0.0015 & Chromobius & CPU / FS & 100k & $3.47\times10^{-3}$ & $9.858$ & $1.18$ / $1.54$ \\
 &  & Tesseract & CPU / FS & 100k & $2.47\times10^{-4}$ & $57.8\,\mathrm{ms}$ & $6.48\,\mathrm{s}$ / $14.8\,\mathrm{s}$ \\
 &  & TCBP-JOBS & GPU / FS & 100k & $2.80\times10^{-4}$ & $153.9$ & $14.6$ / $51.0$ \\[0.5pt]
color SD $d=9$ & 0.0015 & Chromobius & CPU / FS & 100k & $2.04\times10^{-3}$ & $21.02$ & $2.51$ / $3.20$ \\
 &  & Tesseract & CPU / FS & 100k & $1.09\times10^{-4}$ & $126\,\mathrm{ms}$ & $13.6\,\mathrm{s}$ / $23.8\,\mathrm{s}$ \\
 &  & TCBP-JOBS & GPU / FS & 100k & $6.98\times10^{-5}$ & $604.4$ & $54.7$ / $201$ \\[0.5pt]
color SD $d=11$ & 0.0015 & Chromobius & CPU / FS & 100k & $1.28\times10^{-3}$ & $36.27$ & $4.33$ / $5.29$ \\
 &  & Tesseract & CPU / FS & 100k & $2.81\times10^{-4}$ & $226\,\mathrm{ms}$ & $29.4\,\mathrm{s}$ / $34.0\,\mathrm{s}$ \\
 &  & TCBP-JOBS & GPU / FS & 100k & $2.26\times10^{-5}$ & $1.36\,\mathrm{ms}$ & $123$ / $676$ \\
\midrule
BB $[[72,12,6]]$ & 0.001 & Tesseract & CPU / FS & 100k & $1.65\times10^{-5}$ & $61.1\,\mathrm{ms}$ & $6.95\,\mathrm{s}$ / $16.5\,\mathrm{s}$ \\
 &  & TCBP-JOBS & GPU / FS & 100k & $1.84\times10^{-5}$ & $155.7$ & $14.1$ / $97.9$ \\
 &  & SW Relay-BP & GPU / SW & 100k & $6.08\times10^{-5}$ [raw 716/724] & $928.8$ & $2.19$ / $10.7$ \\
 &  & Relay-BP (full) & GPU / FS & 10k & $6.31\times10^{-3}$ [per-$k$ diff] & $20.9\,\mathrm{ms}$ & $25.5$ / $5.76\,\mathrm{s}$ \\
 &  & BP+LSD-CS-1 & CPU / FS & 100k & $1.64\times10^{-3}$ & $23.1\,\mathrm{ms}$ & $2.76\,\mathrm{s}$ / $3.13\,\mathrm{s}$ \\
 &  & BP+OSD-CS-10 & CPU / FS & 10k & $9.75\times10^{-4}$ & $3.62\,\mathrm{s}$ & $427\,\mathrm{s}$ / $513\,\mathrm{s}$ \\[0.5pt]
BB $[[144,12,12]]$ & 0.001 & TCBP-JOBS & GPU / FS & 100k & $0$ ($<3.20\times10^{-7}$) [batched OOM] & $576.7$ & $45.0$ / $365$ \\
 &  & SW Relay-BP & GPU / SW & 100k & $5.83\times10^{-7}$ [raw 5/7] & $1.07\,\mathrm{ms}$ & $5.68$ / $17.8$ \\
 &  & BP+LSD-CS-1 & CPU / FS & 100k & $5.60\times10^{-5}$ & $50.3\,\mathrm{ms}$ & $5.97\,\mathrm{s}$ / $6.69\,\mathrm{s}$ \\
\bottomrule
\end{tabular*}
}

\end{table*}

\subsection{Logical error rates and paired comparisons}
\label{app:paired}

\emph{Logical error rate per round.} Let $K$ be the number of failures in $N$ simulated shots of $R$ rounds each. For a failure fraction $F=K/N<1/2$, the effective logical error rate per round is
\begin{equation}
\epsilon=g_R(F)=\frac{1-(1-2F)^{1/R}}{2}.
\label{eq:eps_from_fer}
\end{equation}
For a single logical bit, this relation follows from the probability of an odd number of independent flips with probability $\epsilon$ per round. For a block encoding several logical qubits, we apply the same conversion to the fraction of shots with at least one logical error. The resulting rate describes the block as a whole.

\emph{Sampling uncertainty.} The error bars for the reference decoders in Fig.~\ref{fig:main} show one binomial standard error propagated through Eq.~\eqref{eq:eps_from_fer},
\begin{equation}
\sigma_\epsilon=\frac{\sqrt{F(1-F)/N}}{R(1-2F)^{1-1/R}}.
\label{eq:sigma_eps}
\end{equation}
For GSMD, the same figure shows the individual models and their mean.

For the reference decoders in Fig.~\ref{fig:landscape}(a--d), we use $95\%$ \newtext{Wilson confidence intervals~\cite{wilson1927}} because they remain informative even when few or no logical failures are observed. Let $q\approx1.96$ denote the $97.5$th percentile of the standard normal distribution. The endpoints for the failure fraction are
\begin{equation}
 F_{\pm}=\frac{F+q^2/(2N)\ \pm\ q\sqrt{F(1-F)/N+q^2/(4N^2)}}{1+q^2/N}.
 \label{eq:wilson}
\end{equation}
Applying $g_R$ to both endpoints gives the interval for $\epsilon$. When no failures are observed, Table~\ref{tab:baselines} reports the upper limit $g_R(F_+)$.

\emph{Variation across training seeds.} For GSMD, we convert each model's failure fraction to a rate per round before averaging across the models included in Table~\ref{tab:sim}. The sample standard deviation describes variation across trained models. Since all models see the same shots, this spread does not measure uncertainty due to the finite test set.

At fixed physical error rate $p$, we estimate the error suppression factor $\Lambda$ from a linear fit of $\ln\epsilon$ against code distance $d$, with a free intercept and equal weight for each distance. The fitted slope $b_d$ gives $\Lambda=\exp(-2b_d)$.

\emph{Paired comparisons.} For two decoders evaluated on the same shots, let $n_{01}$ count the shots on which only the first decoder succeeds and $n_{10}$ those on which only the second succeeds. We compare the paired failure proportions using McNemar's test~\cite{mcnemar1947}. We use the uncorrected signed statistic
\begin{equation}
 z=\frac{n_{01}-n_{10}}{\sqrt{n_{01}+n_{10}}}.
 \label{eq:mcnemar}
\end{equation}
In comparisons involving GSMD, we take it as the first decoder. Positive $z$ therefore favors GSMD. If both counts vanish, we set $z=0$. Values with $|z|<2$ give no clear separation by this criterion. For exact comparisons between reference decoders, we use a binomial distribution with $n_{01}+n_{10}$ trials and success probability $1/2$. The two-sided $p$-value is twice the smaller inclusive tail probability, capped at one.

For each simulated circuit and distance in Table~\ref{tab:sim}, the paired counts and $z$ refer to the model with the fewest failures on the full test set among those used to compute the mean. Ties favor the lower seed number. The same model enters every comparison at that operating point. Because selection uses test performance, these statistics describe the selected model and do not test the mean across seeds. The rate ratios use the seed mean. We retain the individual results for each seed. Appendix~\ref{app:round_sampling} describes the paired analysis across all models in the ablation study.

\subsection{Experimental data}
\label{app:experimental_data}

\emph{Data splits.} For each patch, measurement basis and experiment length, the $50{,}000$ shots comprise $25{,}000$ training shots, $10{,}000$ validation shots and $15{,}000$ test shots. On Sycamore, the even-indexed shots form the training set. The first $10{,}000$ odd-indexed shots form the validation set and the remaining $15{,}000$ the test set.

On Willow, we process the experiments in order of increasing length and then by patch identifier. A single NumPy \texttt{RandomState} initialized with seed~42 generates one permutation of the shot indices per experiment. The first $25{,}000$ indices select the training shots, the next $10{,}000$ the validation shots and the remainder the test shots.

\emph{Paired comparisons.} For each reference decoder, we select the supplied logical predictions at the same test indices as for GSMD. At fixed distance and basis, we sum $n_{01}$ and $n_{10}$ over all patches and experiment lengths before computing $z$ from Eq.~\eqref{eq:mcnemar}. This comparison asks which decoder fails on fewer shots. The fit below measures how quickly the logical fidelity decreases with the number of rounds.

\emph{Logical error rate per round.} At each length $R$, summing over patches gives $K_R$ failures in $N_R$ test shots. The logical error probability is $E(R)=K_R/N_R$, and the logical fidelity is $\mathcal F(R)=1-2E(R)$. For each distance and basis, we fit
\begin{equation}
 \ln\mathcal F(R)=\ln\mathcal F_0+R\ln(1-2\epsilon).
 \label{eq:log_fidelity}
\end{equation}
The intercept $\ln\mathcal F_0$ and slope $b_R=\ln(1-2\epsilon)$ are free parameters. The slope determines the logical error rate per round, $\epsilon=(1-\exp b_R)/2$.

Our primary estimate, $\epsilon_{\mathrm{all}}$, gives equal weight to each experiment length to characterize the decay over the full measured range. All $13$ measured lengths have positive fidelity and enter the fit, with $R=1,3,\ldots,25$ on Sycamore and $R=10,30,\ldots,250$ on Willow.

To assess sensitivity to the choice of weights, we also calculate $\epsilon_{\mathrm{wtd}}$ by weighting each point by the inverse of the propagated variance
\begin{equation}
 \sigma^2_{\ln\mathcal F}=
 \frac{4}{\mathcal F(R)^2}\max\!\left\{\frac{E(R)[1-E(R)]}{N_R},10^{-18}\right\}.
 \label{eq:log_fid_var}
\end{equation}
The lower bound keeps the weight finite when no failures are observed. On Sycamore, we repeat both fits without $R=1$ to assess the influence of the shortest experiment.

\section{Extended results}
\label{app:extended}

\subsection{Distance scaling}
\label{app:scaling}

\begin{figure*}[p]
\centering
\includegraphics[width=\textwidth]{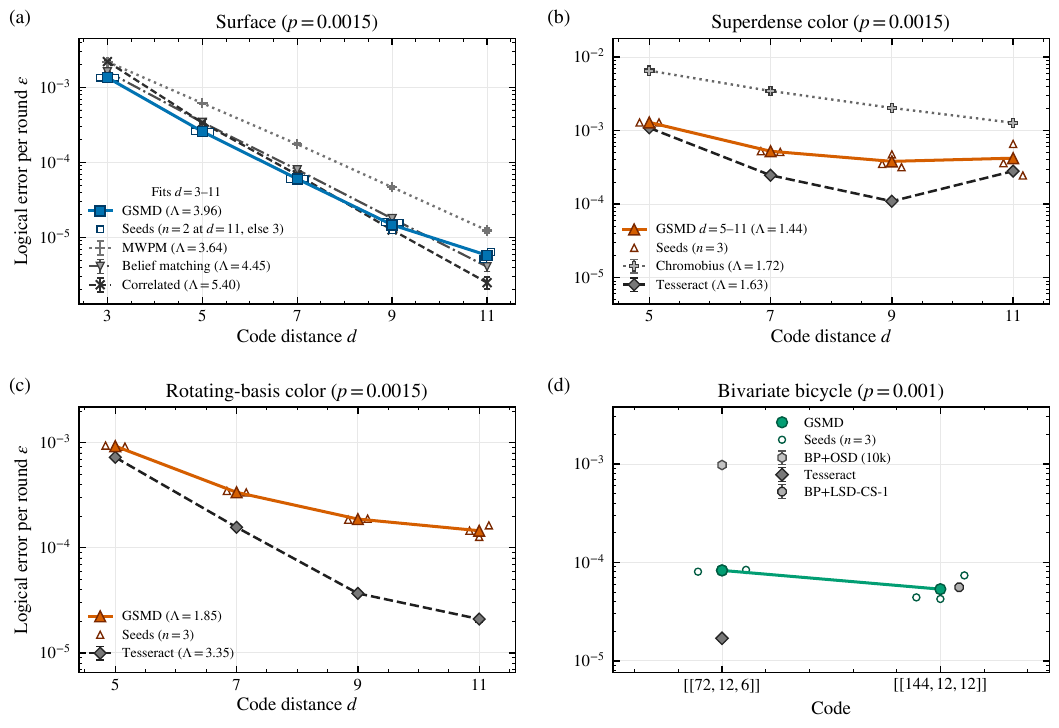}
\caption{\textbf{Logical error rate per round for (a)~the rotated surface code, (b)~the superdense color code, (c)~the rotating-basis color code and (d)~the bivariate bicycle codes.} All experiments use $R=120$ rounds, with $p=0.0015$ in (a) to (c) and $p=0.001$ in (d). Open markers show individual GSMD models and filled colored markers their mean over three models, except for the distance-11 surface code, where we use two. Some markers overlap. Reference error bars show one propagated binomial standard error. The fits for $\Lambda$ cover $d=3$ to $11$ in (a). In (b) and (c), all fits cover $d=5$ to $11$. Both panels use the November build of Tesseract (Appendix~\ref{app:reference_decoders}). BP+OSD in (d) uses $10{,}000$ shots. Both GSMD means in (d) use all $100{,}000$ shots. On the same $10{,}000$ shots as BP+OSD, the GSMD mean for $[[72,12,6]]$ is $8.39\times10^{-5}$ per round. The BP+LSD-CS-1 marker and error bar in (d) are offset horizontally for visibility. See Table~\ref{tab:sim} for the individual comparisons and their qualifications.}
\label{fig:main}
\end{figure*}

Figure~\ref{fig:main} shows how the change in logical error rate with code distance compares with the variation across training seeds. For the surface code at $d=9$, the models trained with seeds~42, 43 and~44 fail on $192$, $150$ and $188$ of the same $100{,}000$ shots, respectively. Correlated matching fails on $151$ shots. The paired statistic $z=+0.1$ in Table~\ref{tab:sim} compares seed~43 with correlated matching. The mean logical error rate per round across the three models is $17\%$ higher than that of correlated matching.

On the superdense color code at $d=11$, the three GSMD models fail on $4{,}155$, $7{,}326$ and $2{,}860$ of the same $100{,}000$ shots, compared with $3{,}266$ for Tesseract. Only the model used for the paired comparison has fewer failures than Tesseract. The mean logical error rate per round is $(4.22\pm2.14)\times10^{-4}$, about $10.5\%$ higher than at $d=9$. The fitted suppression factor therefore falls from $1.84$ over $d=5$ to $9$ to $1.44$ when we include $d=11$.

\begin{table*}[tp]
\caption{Simulated memory experiments at $R=120$ rounds. The $\epsilon$ column gives the mean logical error rate per round and its sample standard deviation across three training seeds, except for the surface code at $d=11$, where we use seeds~42 and~44 (Appendix~\ref{app:sim_training}). The ratio compares the mean with the reference rate $\epsilon_{\mathrm{ref}}$. The paired counts $n_{01},n_{10}$ and $z$ describe the model with the fewest test failures among those included in the mean (Appendix~\ref{app:paired}). At $d=11$, the paired comparisons use seed~42 for the surface code and seed~43 for the rotating-basis color code. Positive $z$ favors GSMD. Each test set contains $100{,}000$ shots. For BP+OSD on $[[72,12,6]]$, the reference rate, ratio and paired counts use the first $10{,}000$ shots. The GSMD rate shown uses all $100{,}000$. For superdense color at $d=5$, the three models fail on $13{,}339$, $13{,}412$ and $13{,}358$ shots for seeds~42, 43 and~44, respectively. To obtain the predictions for the paired tests, we decoded the same shots in the same order and reproduced these counts. For superdense color, the paired comparisons use seed~42 at $d=5$ and seed~44 at $d=7,9,11$. For $[[144,12,12]]$ they use seed~43.}
\label{tab:sim}
% AUTO-GENERATED by sparse-mamba-paper/scripts/render_tables.py from data/ -- DO NOT EDIT BY HAND.
\begin{ruledtabular}
\begin{tabular}{llllllll}
code & $p$ & reference (100k) & $\epsilon_{\mathrm{ref}}$ & $\epsilon$ (mean $\pm$ std) & ratio & $n_{01}/n_{10}$ & $z$ \\
\colrule
surface $d=3$ & 0.0015 & MWPM & $2.20\times10^{-3}$ & $(1.353 \pm 0.001)\times10^{-3}$ & $0.616\times$ & $11349/4698$ & $+52.5$ \\
 &  & Correlated matching & $2.21\times10^{-3}$ &  & $0.613\times$ & $11113/4382$ & $+54.1$ \\
 &  & Belief matching & $1.62\times10^{-3}$ &  & $0.835\times$ & $4746/2495$ & $+26.5$ \\
surface $d=5$ & 0.0015 & MWPM & $6.16\times10^{-4}$ & $(2.58 \pm 0.02)\times10^{-4}$ & $0.419\times$ & $4787/887$ & $+51.8$ \\
 &  & Correlated matching & $3.39\times10^{-4}$ &  & $0.761\times$ & $1726/798$ & $+18.5$ \\
 &  & Belief matching & $3.43\times10^{-4}$ &  & $0.751\times$ & $1688/710$ & $+20.0$ \\
surface $d=7$ & 0.0015 & MWPM & $1.75\times10^{-4}$ & $(6.05 \pm 0.01)\times10^{-5}$ & $0.345\times$ & $1596/257$ & $+31.1$ \\
 &  & Correlated matching & $6.85\times10^{-5}$ &  & $0.883\times$ & $411/315$ & $+3.6$ \\
 &  & Belief matching & $8.00\times10^{-5}$ &  & $0.756\times$ & $537/305$ & $+8.0$ \\
surface $d=9$ & 0.0015 & MWPM & $4.68\times10^{-5}$ & $(1.47 \pm 0.19)\times10^{-5}$ & $0.315\times$ & $469/61$ & $+17.7$ \\
 &  & Correlated matching & $1.26\times10^{-5}$ &  & $1.170\times$ & $89/88$ & $+0.1$ \\
 &  & Belief matching & $1.79\times10^{-5}$ &  & $0.825\times$ & $151/87$ & $+4.1$ \\
surface $d=11$ & 0.0015 & MWPM & $1.24\times10^{-5}$ & $(5.80 \pm 0.89)\times10^{-6}$ & $0.466\times$ & $126/39$ & $+6.8$ \\
 &  & Correlated matching & $2.50\times10^{-6}$ &  & $2.32\times$ & $19/51$ & $-3.8$ \\
 &  & Belief matching & $4.09\times10^{-6}$ &  & $1.42\times$ & $36/49$ & $-1.4$ \\
\colrule
color $d=5$ & 0.0015 & Tesseract & $7.27\times10^{-4}$ & $(9.29 \pm 0.10)\times10^{-4}$ & $1.28\times$ & $2176/4084$ & $-24.1$ \\
color $d=7$ & 0.0015 & Tesseract & $1.58\times10^{-4}$ & $(3.37 \pm 0.10)\times10^{-4}$ & $2.14\times$ & $662/2588$ & $-33.8$ \\
color $d=9$ & 0.0015 & Tesseract & $3.67\times10^{-5}$ & $(1.88 \pm 0.02)\times10^{-4}$ & $5.11\times$ & $185/1919$ & $-37.8$ \\
color $d=11$ & 0.0015 & Tesseract & $2.10\times10^{-5}$ & $(1.46 \pm 0.18)\times10^{-4}$ & $6.94\times$ & $182/1436$ & $-31.2$ \\
\colrule
color (superdense) $d=5$ & 0.0015 & Chromobius & $6.54\times10^{-3}$ & $(1.295 \pm 0.004)\times10^{-3}$ & $0.198\times$ & $32473/6102$ & $+134.3$ \\
 &  & Tesseract & $1.09\times10^{-3}$ &  & $1.186\times$ & $3068/4873$ & $-20.3$ \\
color (superdense) $d=7$ & 0.0015 & Chromobius & $3.47\times10^{-3}$ & $(5.24 \pm 0.12)\times10^{-4}$ & $0.151\times$ & $25124/2610$ & $+135.2$ \\
 &  & Tesseract & $2.47\times10^{-4}$ &  & $2.12\times$ & $1089/3995$ & $-40.8$ \\
color (superdense) $d=9$ & 0.0015 & Chromobius & $2.04\times10^{-3}$ & $(3.82 \pm 0.83)\times10^{-4}$ & $0.187\times$ & $17476/1772$ & $+113.2$ \\
 &  & Tesseract & $1.09\times10^{-4}$ &  & $3.49\times$ & $825/3205$ & $-37.5$ \\
color (superdense) $d=11$ & 0.0015 & Chromobius & $1.28\times10^{-3}$ & $(4.22 \pm 2.14)\times10^{-4}$ & $0.330\times$ & $12006/1634$ & $+88.8$ \\
 &  & Tesseract & $2.81\times10^{-4}$ &  & $1.50\times$ & $2894/2488$ & $+5.5$ \\
\colrule
$[[72,12,6]]$ & 0.001 & Tesseract & $1.70\times10^{-5}$ & $(8.30 \pm 0.21)\times10^{-5}$ & $4.89\times$ & $33/787$ & $-26.3$ \\
 &  & BP+OSD (10k) & $9.75\times10^{-4}$ &  & $0.086\times$ & $996/48$ & $+29.3$ \\
$[[144,12,12]]$ & 0.001 & BP+LSD-CS-1 & $5.60\times10^{-5}$ & $(5.35 \pm 1.76)\times10^{-5}$ & $0.956\times$ & $648/489$ & $+4.7$ \\
\end{tabular}
\end{ruledtabular}

\par\smallskip\noindent{\footnotesize For the superdense color code at $d=9,11$, streaming and full-shot decoding produced different final logits. The logical predictions nevertheless agreed on all $16$ comparison shots per model. We report full-shot accuracy on $100{,}000$ shots.\par}
\end{table*}

\subsection{Physical error-rate sweeps}
\label{app:psweeps}

\begin{figure*}[tp]
\centering
\includegraphics[width=\textwidth]{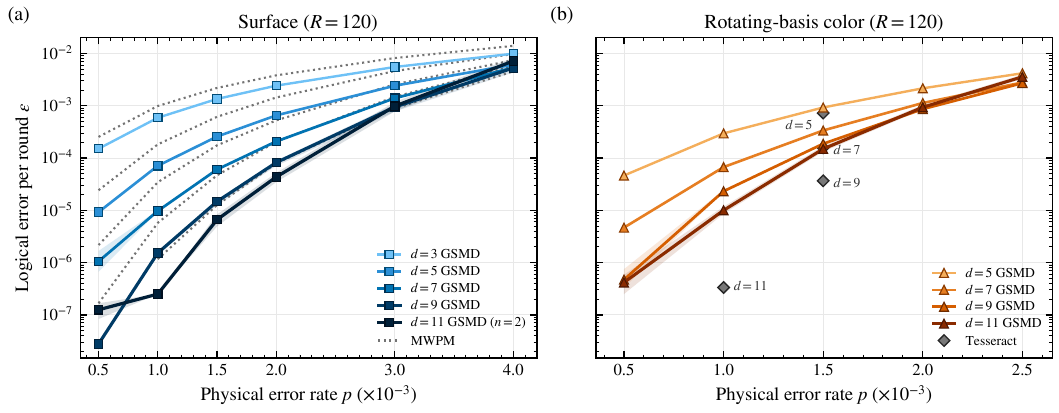}
\caption{\textbf{Logical error rate per round $\epsilon$ as a function of the physical error rate $p$ at $R=120$ for (a)~surface and (b)~rotating-basis color codes.} Solid curves show the mean across $n$ training seeds. Shading spans the individual values where all rates are positive. The distance-11 surface code uses seeds~42 and~44, and all other codes use three seeds. Dotted curves show MWPM on the same $100{,}000$ shots per point. At $p=0.0005$, the distance-9 surface models make $(1,0,0)$ errors and MWPM makes two. At $d=11$, the counts are $(2,1)$ for seeds~42 and~44 and zero for MWPM. Zero values cannot be shown on the logarithmic axis. Diamonds in (b) show the August build of Tesseract at $p=0.0015$ for $d=5,7,9$ and $p=0.001$ for $d=11$.}
\label{fig:sweeps_p}
\end{figure*}

To test how decoding accuracy depends on the noise strength, we vary the physical error rate $p$ at fixed $R=120$ without retraining. For surface codes at $d=3,5,7,9$, the mean logical error rate per round stays below that of MWPM throughout the sweep [Fig.~\ref{fig:sweeps_p}(a)]. At $d=11$, both models outperform MWPM at the sampled values from $p=0.001$ to $0.002$. At $p=0.003$, seed~42 gives a lower error rate than MWPM and seed~44 a higher one. Their mean is $10\%$ higher than the MWPM rate. At $p=0.004$, above the training range, the mean reaches $7.19\times10^{-3}$ per round compared with $4.56\times10^{-3}$ for MWPM.

For the rotating-basis color code, increasing the distance from $9$ to $11$ reduces the mean logical error rate by $20\%$ at $p=0.0015$ but increases it by $8\%$ at $p=0.002$ [Fig.~\ref{fig:sweeps_p}(b)]. The crossing of two finite-distance curves alone does not establish a threshold.

\subsection{Experiment length and ablations}
\label{app:length}

\begin{figure*}[tp]
\centering
\includegraphics[width=\textwidth]{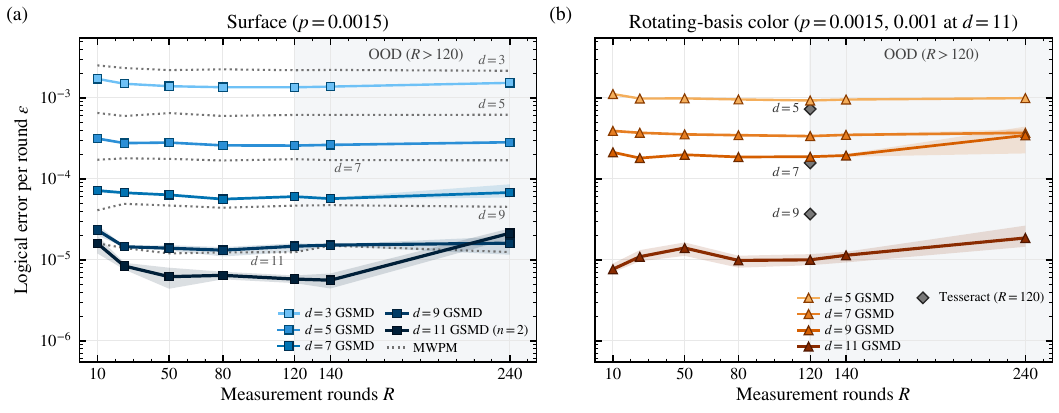}
\caption{\textbf{Logical error rate per round $\epsilon$ for (a)~surface and (b)~rotating-basis color codes as a function of the number of rounds $R$.} The shaded background marks lengths beyond the training range. We use $p=0.0015$ except at $d=11$ in (b), where $p=0.001$ for all seven lengths. Solid curves show the mean across three independently trained models, except for the surface code at $d=11$, where we use two. The bands span the individual model rates. Dotted curves in (a) show MWPM evaluated on the same test shots. Diamonds in (b) show Tesseract at $R=120$. The Tesseract rate at $d=11$ of $3.33\times10^{-7}$ lies below the plotted range in (b).}
\label{fig:length}
\end{figure*}

GSMD carries a fixed-size state between rounds, so the cost of processing each new round is independent of the preceding measurement history. To test whether GSMD also retains its accuracy, we extend the experiments beyond the maximum training length of $120$ rounds without retraining. Figure~\ref{fig:length} shows the accuracy of the final logical prediction for experiments up to twice the maximum training length. The network weights stay fixed, and each length uses the detector tables for its own circuit. At $R=140$ and $240$, the normalized time defined in Sec.~\ref{sec:features} reaches one at $t=120$ on the surface code and $t=119$ on the rotating-basis color code. It remains one for all subsequent slices.

Between $R=25$ and $120$ rounds, the mean logical error rate per round ranges from $0.89$ to $1.12$ times its $R=120$ value across surface codes at $d=3$ to $9$ and rotating-basis color codes at $d=5$ to $9$. At $R=10$, where boundary slices contribute more to the overall error rate, this range increases to $1.13$ to $1.58$. At $d=11$, the surface-code rate reaches $2.76$ times its $R=120$ value at $R=10$, while the rotating-basis color-code rate at $p=0.001$ reaches $1.40$ times its $R=120$ value at $R=50$. Both estimates are subject to substantial sampling uncertainty because few logical failures occur.

At $R=140$, just beyond the training range, the mean logical error rates remain within $0.94$ to $1.14$ times their $R=120$ values across all distances tested. At $R=240$, the rates for surface codes at $d=3$ to $9$ and rotating-basis color codes at $d=5,7$ are only $7\%$ to $13\%$ higher than at $R=120$. The degradation is more pronounced at larger distances. On the rotating-basis color code, the mean rates increase by factors of $1.84$ and $1.86$ at $d=9$ and $11$, respectively. The entire length sweep uses $p=0.0015$ at $d=9$ and $p=0.001$ at $d=11$.

On the surface code at $p=0.0015$ and $d=11$, both GSMD models outperform MWPM at all tested lengths from $25$ to $140$ rounds but fall behind it at $240$ rounds. From $120$ to $240$ rounds, MWPM's error rate per round changes by less than $1\%$, while the mean rate for GSMD rises by a factor of $3.68$. At $240$ rounds, the two models fail on $584$ and $435$ of the same $100{,}000$ shots, compared with $299$ for MWPM.

One possible explanation for the loss of accuracy in longer experiments lies in the readout, which averages the output vectors of all tokens. A fault near the end of an experiment can affect only the last few vectors, which contribute a decreasing fraction of the average as the experiment grows longer. This may make late logical flips harder to detect.

Even models with nearly identical accuracy at the training limit can generalize quite differently. On the rotating-basis color code at $d=9$, the three models' error rates agree to within $3\%$ at $120$ rounds. At $240$ rounds, the highest rate is more than twice the lowest. At this length, the sample standard deviation across training seeds reaches approximately $36\%$ of the mean for the rotating-basis color code at both $d=9$ and $11$, and $23\%$ to $25\%$ for the surface code at $d=7,9$.

\subsubsection{Ablations and generalization}
\label{sec:ablation}

\begin{figure*}[!tp]
\centering
\includegraphics[width=\textwidth]{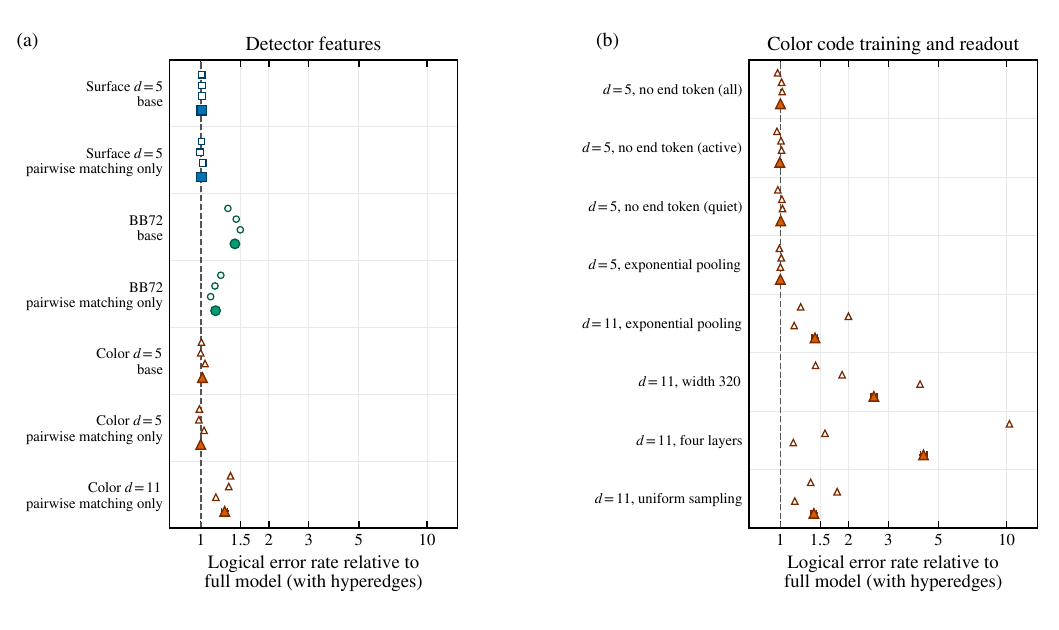}
\caption{\textbf{Effects of detector features, training and readout on the logical error rate per round.} \textbf{(a)} Detector features for the surface, rotating-basis color and $[[72,12,6]]$ bivariate bicycle (BB72) codes. \textbf{(b)} Training and readout on the rotating-basis color code. The filled symbols show the mean rate for each variant divided by that of the full model. Ratios above one favor the full model. Open symbols show individual ratios for the three pairs of models with matching seed labels. Bars give unadjusted $95\%$ paired bootstrap intervals over test shots for the fixed models. Table~\ref{tab:ablations} gives the numerical limits where the symbols obscure the bars. In active shots, at least one detector fires in the final time slice. In quiet shots, none fires. All experiments use $120$ rounds, with $p=0.0015$ for surface and color codes and $p=0.001$ for BB72.}
\label{fig:ablations}
\end{figure*}

To determine when GSMD benefits from correlations among detection events, we first compare models with and without explicit matching of three- and four-detector patterns. We then examine the end token, the pooling of token vectors, the network size and the distribution of experiment lengths during training. For each circuit, distance, physical error rate and experiment length, we generate $100{,}000$ test shots after training. We evaluate all three independently trained models of each variant on the same shots. All color-code results in this section use rotating bases. Unless stated otherwise, we compare mean logical error rates per round after $120$ rounds (Fig.~\ref{fig:ablations} and Table~\ref{tab:ablations}).

\emph{Fault correlations.} The pairwise and full models have the same number of parameters and use the same static information about faults. Only the full model checks each shot for three- and four-detector patterns. At $d=5$, this step gives no clear improvement on either the surface or the color code. On the color code, for example, the pairwise model makes just three more errors on average per $100{,}000$ shots ($p$-value $0.938$). At $d=11$ on the same code, the full model reduces the mean logical error rate per round by $22\%$ relative to the pairwise model [Fig.~\ref{fig:ablations}(a)]. The static probabilities alone therefore do not account for the gain at this distance. On the $[[72,12,6]]$ bicycle code, the reduction is $14\%$. Here the larger patterns also determine the shot-dependent weights for individual logical observables, so this comparison measures their combined effect.

\emph{End token.} Without the end token, a quiet final slice leaves the logical prediction unchanged. We therefore examine these shots separately, as they account for about $70\%$ of the color-code shots at $d=5$. Removing the end token changes the mean logical error rate per round by less than $0.1\%$ overall. The paired intervals for the rate ratio include one both with and without detection events in the final slice [Fig.~\ref{fig:ablations}(b)].

\emph{Pooling.} If averaging over all tokens gives too little weight to late detection events, giving more weight to recent tokens might improve accuracy in long experiments. After $120$ rounds, replacing the running mean with an exponential moving average has little effect at $d=5$ but raises the mean logical error rate per round by $42\%$ at $d=11$ [Fig.~\ref{fig:ablations}(b)]. In a separate comparison at $240$ rounds, the ratio of the rates for exponential and mean pooling is $0.99$ at $d=5$ and $2.47$ at $d=11$. At $d=11$, the individual ratios range from $0.86$ to $5.85$. The larger mean thus masks substantial variation across trained models.

\emph{Network size.} To test whether a smaller network retains the accuracy of the full model, we reduce the width and depth separately on the color code at $d=11$. Reducing $\dmodel$ from $512$ to $320$ increases the mean logical error rate per round by a factor of $2.59$. Reducing the number of layers from six to four increases it by a factor of $4.29$ [Fig.~\ref{fig:ablations}(b)]. The individual ratios range from $1.43$ to $4.14$ for the narrower model and from $1.14$ to $10.29$ for the four-layer model. One of the three four-layer models therefore accounts for much of the increase.

\begin{figure}[htbp]
\centering
\includegraphics[width=\columnwidth]{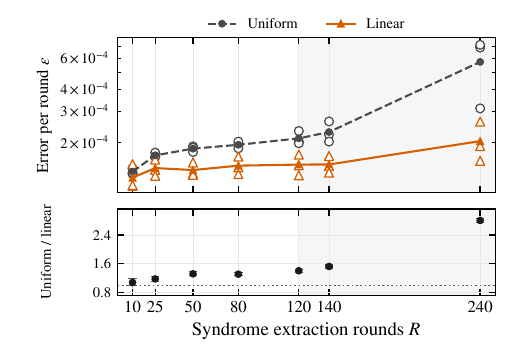}
\caption{\textbf{Effect of sampling experiment lengths during training.} The rotating-basis color code uses $d=11$ and $p=0.0015$ at all seven lengths. We sample training lengths uniformly or with probability proportional to $R$ (linear). \textbf{Top.} Open symbols show the logical error rate per round for each of the three trained models. Filled symbols show their mean. \textbf{Bottom.} The points show the mean rate under uniform sampling divided by the mean rate under linear sampling. Bars show pointwise $95\%$ paired bootstrap intervals for the fixed models. Shading marks lengths beyond the $120$-round training limit.}
\label{fig:si_round_sampling}
\end{figure}

\emph{Sampling experiment lengths.} To test whether training more often on long experiments improves accuracy, we compare sampling lengths in proportion to $R$ with uniform sampling. We use the rotating-basis color code at $d=11$ and $p=0.0015$ at all seven lengths, with independent test sets at each length. This experiment is separate from the $p=0.001$ sweep in Fig.~\ref{fig:length}(b). The mean logical error rate per round increases more from $25$ to $120$ rounds under uniform sampling than under sampling proportional to $R$. The difference between the two increases is $3.53\times10^{-5}$ per round, with a paired $95\%$ confidence interval of $[2.48,4.56]\times10^{-5}$ (Table~\ref{tab:ablations}). At $120$ rounds, uniform sampling gives $1.41$ times the rate obtained with sampling proportional to $R$. From $120$ to $240$ rounds, the mean rate rises by $36\%$ with sampling proportional to $R$ and by $171\%$ with uniform sampling. At twice the training limit, the mean rate under uniform sampling is $2.80$ times that under sampling proportional to $R$ (Fig.~\ref{fig:si_round_sampling}). Giving longer experiments more weight during training therefore improves accuracy even beyond the training range in this comparison.

\subsubsection{Paired ablations}
\label{app:round_sampling}

For each comparison, we pair predictions by test shot across the three models of each variant and the three reference models. We use $p=0.0015$ for the surface and rotating-basis color codes and $p=0.001$ for the $[[72,12,6]]$ bicycle code. For each model we compute the logical error rate per round using Eq.~\eqref{eq:eps_from_fer}, then average the three rates with equal weights.

The primary comparison tests the contribution of three- and four-detector patterns on the rotating-basis color code at $d=5$. The pairwise and full models have the same width and share the neighbor features, detector history, static logical-flip fractions and pair matches. The pairwise model sets offsets $+5$ and $+7$ in Table~\ref{tab:features} to zero and omits the contributions of larger patterns to the logical-flip weights. The base model omits the second feature projection.

For $[[72,12,6]]$, no one- or two-detector mechanism flips a logical observable. The full model therefore adds both the larger patterns and the shot-dependent logical-flip weights. At color $d=11$, the feature comparison includes only the pairwise and full models. For the rotating-basis color code at $d=5$, we train three full models specifically for this comparison. For all other codes and distances, the full models are those used in the main benchmarks. At $d=5$ on the surface code, the variants train from scratch for two million updates, while the full models continue training from the checkpoints in Table~\ref{tab:runs}.

The exponential pooling variant replaces the running mean by a weighted average in each output channel. After a token with output $h$, the previous value $m$ becomes $(1-a)m+ah$, starting from $m=0$. Each channel has its own learned weight $a=\tfrac12\sigma(v)$, where $\sigma$ is the sigmoid and the parameter $v$ is initialized so that $a=0.1$.

We compare each variant with the full model and the base model with the pairwise model where both are available. For shot $i$, let $D_i$ be the fraction of variant models that fail minus the fraction of reference models that fail. Its mean over the $N$ shots in the comparison is $\bar D$. Positive values of $10^5\bar D$ in Table~\ref{tab:ablations} favor the reference. For each comparison we also divide the mean logical error rate per round of the variant by that of the reference. Figure~\ref{fig:ablations} shows the comparisons with the full model.

For each of $2{,}000$ bootstrap replicates, we resample shot indices jointly across the six models and recompute the failure difference and rate ratio. The central $95\%$ intervals describe uncertainty from the finite test set for these fixed models. They exclude variation due to training. We test $\bar D$ against zero using a two-sided normal test with standard error $s_D/\sqrt{N}$, where $s_D$ is the sample standard deviation of $D_i$. We test the primary comparison at the $0.05$ level and apply the Holm correction jointly to the $18$ secondary tests. These comprise nine further feature comparisons, six changes to the network or training, two subsets defined by detection events in the final slice and one comparison of error growth.

For each training schedule in Fig.~\ref{fig:si_round_sampling}, we define error growth as the mean logical error rate per round at $120$ rounds minus its value at $25$ rounds. We define $\Delta G$ as the difference in growth between the two schedules, subtracting the growth under linear sampling from that under uniform sampling. We resample shots independently at the two lengths. For the test of $\Delta G$, we propagate the paired uncertainty through Eq.~\eqref{eq:eps_from_fer} and add the variance contributions from the two lengths. The other lengths illustrate the dependence on $R$ and do not enter this test.

We require the paired test to reject at the $0.05$ level, with the Holm correction for secondary comparisons. We also require the applicable intervals to exclude zero for differences and one for ratios. To show how the effect varies across trained models, Fig.~\ref{fig:ablations} also gives the rate ratio for each variant and reference model trained with the same seed. Models trained with the same seed need not have seen the same training shots.

On the color code at $d=5$, the mean logical error rate of the base model exceeds those of the full and pairwise models by $1.69\%$ and $1.65\%$, respectively. Both differences remain statistically significant after Holm correction, although the ordering of the base and full models varies across training seeds. On the same shots, the mean rates of the full models trained for this comparison and those used in the main benchmark differ by $0.12\%$.

\begin{table*}[tp]
\caption{\textbf{Paired comparisons of GSMD variants.} C0--C17 report extra failures per $100{,}000$ shots and the ratio of mean logical error rates per round for the variant relative to the full model unless indicated otherwise. Positive differences and ratios above one indicate more errors for the variant. C18 reports the change in extra failures and $10^6\Delta G$ for uniform versus linear sampling from $25$ to $120$ rounds. Brackets give unadjusted $95\%$ paired bootstrap intervals for the fixed models. For C0--C17, the $p$-values test paired failure differences. For C18, we test $\Delta G$. C0 is the primary test. We apply the Holm correction to C1--C18. Ratios that round to $1.000$ need not indicate equal rates.}
\label{tab:ablations}
% AUTO-GENERATED by sparse-mamba-paper/scripts/render_tables.py from data/ -- DO NOT EDIT BY HAND.
{\small\setlength{\tabcolsep}{2pt}
\begin{ruledtabular}
\begin{tabular}{llrccrr}
Test & Comparison & Shots & Extra failures per $10^5$ & Ratio or $10^6\Delta G$ & Raw $p$ & Holm-adjusted $p$ \\
\colrule
C0 & Color 5, pairwise / full & $100{,}000$ & $3.0\;[-73.7,\,83.0]$ & $1.000\;[0.992,\,1.009]$ & $0.938$ & \textemdash \\
C1 & Surface 5, base / full & $100{,}000$ & $34.3\;[-1.0,\,68.3]$ & $1.012\;[1.000,\,1.024]$ & $0.0575$ & $0.403$ \\
C2 & Surface 5, base / pairwise & $100{,}000$ & $14.0\;[-19.7,\,48.7]$ & $1.005\;[0.993,\,1.017]$ & $0.408$ & $1$ \\
C3 & Surface 5, pairwise / full & $100{,}000$ & $20.3\;[-11.3,\,52.3]$ & $1.007\;[0.996,\,1.018]$ & $0.218$ & $1$ \\
C4 & BB72, base / full & $100{,}000$ & $374.0\;[337.0,\,414.3]$ & $1.416\;[1.367,\,1.470]$ & $<0.001$ & $<0.001$ \\
C5 & BB72, base / pairwise & $100{,}000$ & $227.0\;[195.0,\,261.0]$ & $1.217\;[1.184,\,1.255]$ & $<0.001$ & $<0.001$ \\
C6 & BB72, pairwise / full & $100{,}000$ & $147.0\;[112.7,\,179.7]$ & $1.163\;[1.123,\,1.203]$ & $<0.001$ & $<0.001$ \\
C7 & Color 5, base / full & $100{,}000$ & $152.7\;[73.0,\,235.0]$ & $1.017\;[1.008,\,1.026]$ & $<0.001$ & $0.00196$ \\
C8 & Color 5, base / pairwise & $100{,}000$ & $149.7\;[72.0,\,230.0]$ & $1.017\;[1.008,\,1.026]$ & $<0.001$ & $0.00147$ \\
C9 & Color 11, pairwise / full & $100{,}000$ & $478.0\;[422.0,\,531.7]$ & $1.276\;[1.239,\,1.313]$ & $<0.001$ & $<0.001$ \\
C10 & Color 5, no end token (all) & $100{,}000$ & $5.3\;[-67.3,\,78.0]$ & $1.001\;[0.993,\,1.009]$ & $0.888$ & $1$ \\
C11 & Color 5, exponential pooling & $100{,}000$ & $-2.0\;[-73.0,\,72.3]$ & $1.000\;[0.992,\,1.008]$ & $0.956$ & $1$ \\
C12 & Color 11, exponential pooling & $100{,}000$ & $728.7\;[670.7,\,783.0]$ & $1.422\;[1.382,\,1.461]$ & $<0.001$ & $<0.001$ \\
C13 & Color 11, width 320 & $100{,}000$ & $2624.3\;[2553.3,\,2700.4]$ & $2.590\;[2.510,\,2.671]$ & $<0.001$ & $<0.001$ \\
C14 & Color 11, four layers & $100{,}000$ & $4936.0\;[4851.7,\,5032.0]$ & $4.291\;[4.152,\,4.444]$ & $<0.001$ & $<0.001$ \\
C15 & Color 11, uniform sampling & $100{,}000$ & $702.3\;[645.0,\,759.0]$ & $1.406\;[1.367,\,1.448]$ & $<0.001$ & $<0.001$ \\
C16 & Color 5, no end token (active) & $30{,}382$ & $-53.8\;[-183.2,\,81.2]$ & $0.994\;[0.981,\,1.009]$ & $0.43$ & $1$ \\
C17 & Color 5, no end token (quiet) & $69{,}618$ & $31.1\;[-60.8,\,118.7]$ & $1.003\;[0.993,\,1.013]$ & $0.495$ & $1$ \\
C18 & Color 11, growth & $2\times 10^5$ & $638.3\;[576.3,\,702.0]$ & $35.31\;[24.79,\,45.6]$ & $<0.001$ & $<0.001$ \\
\end{tabular}
\end{ruledtabular}
}

\end{table*}

\subsection{Sycamore and Willow}
\label{app:hw_diag}

\begin{figure*}[p]
\centering
\includegraphics[width=\textwidth]{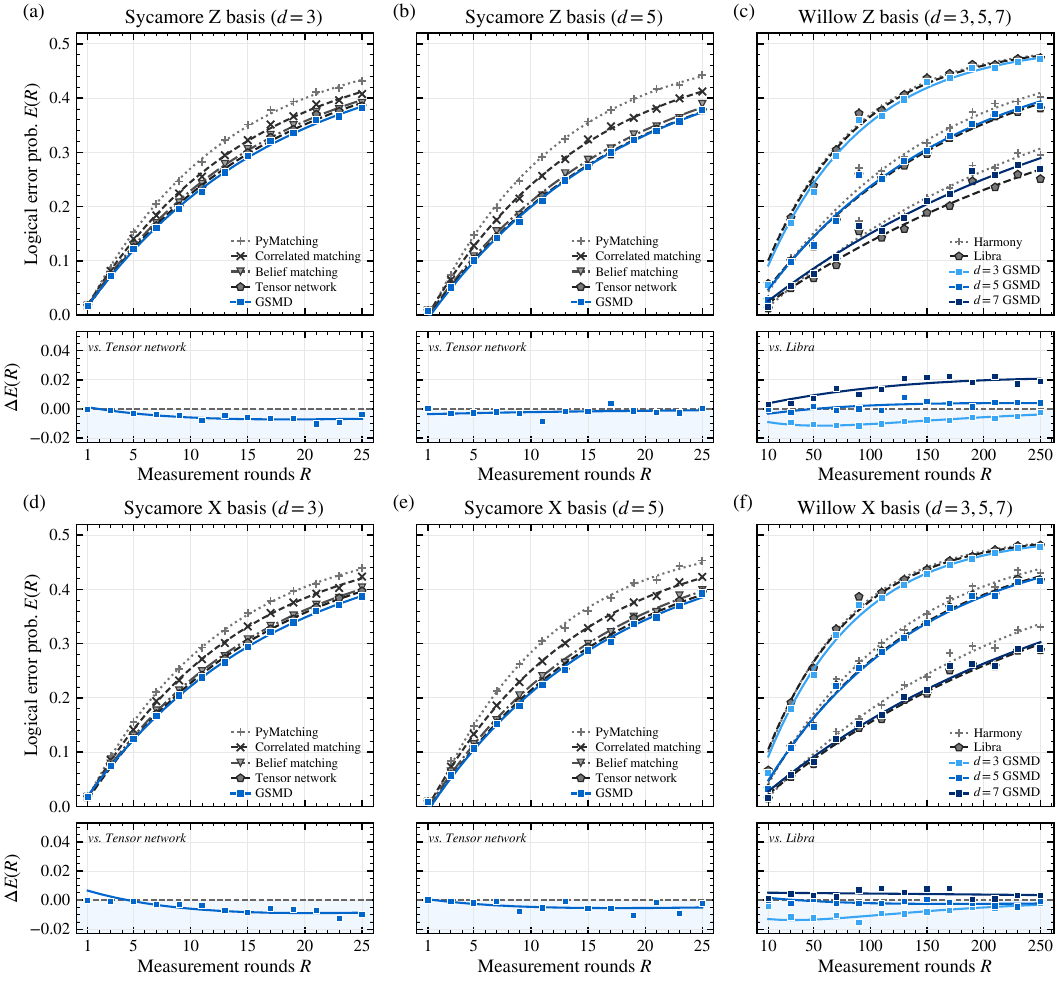}
\caption{\textbf{Logical error probability $E(R)$ after $R$ rounds on the test shots of Fig.~\ref{fig:real}.} The upper and lower rows show the $Z$ and $X$ bases, respectively. Panels (a,d) and (b,e) compare the ensemble with four reference decoders on Sycamore at $d=3$ and $5$. Panels (c,f) compare the ensemble with Harmony and Libra using optimized priors on Willow at $d=3,5,7$. Markers show measured probabilities and curves show the unweighted fits of Eq.~\eqref{eq:log_fidelity}. At $d=5$ on Sycamore, the free intercept allows nine of the ten fits to give negative values at $R=1$, below the plotted range. Each lower strip gives $\Delta E(R)=E_{\mathrm{GSMD}}(R)-E_{\mathrm{ref}}(R)$ for the measurements and fits. The reference is tensor network decoding on Sycamore and Libra on Willow.}
\label{fig:hardware_by_round}
\end{figure*}

Figure~\ref{fig:hardware_by_round} shows why the ordering of two decoders by failure count can differ from their ordering by fitted logical error rate. On Sycamore at $d=5$ in the $Z$ basis, the ensemble makes fewer errors than tensor network decoding at ten of the thirteen lengths. Yet the two unweighted fits give nearly equal rates. Omitting $R=1$ puts the ensemble rate $0.26\%$ above the tensor network rate in the unweighted fit and $0.19\%$ below it in the weighted fit.

On Willow at $d=7$, Libra makes fewer errors than the ensemble at every length in both bases. In the $X$ basis, the ensemble rate exceeds Libra's by $0.8\%$ with equal weights and by $2.4\%$ with inverse-variance weighting. The corresponding differences in the $Z$ basis are $11.8\%$ and $12.4\%$. Tables~\ref{tab:sycamore} and~\ref{tab:willow} give both fits and the paired shot statistics.

Of the ten experimental configurations, Willow at $d=7$ in the $Z$ basis shows the largest spread across seeds. Seeds~42, 43 and~46 give unweighted rates of $(2.658,1.877,1.688)\times10^{-3}$ per round, respectively. The ensemble rate is $1.687\times10^{-3}$, less than $0.1\%$ below that of its best member (Table~\ref{tab:hw_diag}).

\begin{table*}[tp]
\caption{Sycamore logical error rates per round in units of $10^{-2}$. For each basis we pool four patches at $d=3$ and one at $d=5$, giving $780{,}000$ and $195{,}000$ test shots, respectively. Both fits use all thirteen experiment lengths. The signed statistic $z$ compares logical predictions on the same shots. It does not test the difference between fitted rates. Positive $z$ favors the three-model GSMD ensemble.}
\label{tab:sycamore}
% AUTO-GENERATED by sparse-mamba-paper/scripts/render_tables.py from data/ -- DO NOT EDIT BY HAND.
\begin{ruledtabular}
\begin{tabular}{lcccccc}
 & \multicolumn{3}{c}{$Z$ basis} & \multicolumn{3}{c}{$X$ basis} \\
decoder & $\epsilon_{\mathrm{all}}$ ($10^{-2}$) & $\epsilon_{\mathrm{wtd}}$ ($10^{-2}$) & $z$ & $\epsilon_{\mathrm{all}}$ ($10^{-2}$) & $\epsilon_{\mathrm{wtd}}$ ($10^{-2}$) & $z$ \\
\colrule
\multicolumn{7}{l}{\emph{Distance $d=3$ (4 patches, $780{,}000$ disjoint shots per basis)}} \\
GSMD (3-seed ens.) & $2.896$ & $2.892$ & \textemdash & $2.940$ & $2.964$ & \textemdash \\
Tensor network & $3.018$ & $2.997$ & $+14.5$ & $3.123$ & $3.079$ & $+14.6$ \\
Belief matching & $3.104$ & $3.108$ & $+26.9$ & $3.190$ & $3.179$ & $+25.5$ \\
Correlated matching & $3.412$ & $3.425$ & $+52.5$ & $3.617$ & $3.602$ & $+58.1$ \\
PyMatching & $3.978$ & $3.957$ & $+85.7$ & $4.095$ & $4.064$ & $+85.2$ \\
\colrule
\multicolumn{7}{l}{\emph{Distance $d=5$ (1 patch, $195{,}000$ disjoint shots per basis)}} \\
GSMD (3-seed ens.) & $2.813$ & $2.672$ & \textemdash & $2.998$ & $2.840$ & \textemdash \\
Tensor network & $2.814$ & $2.710$ & $+2.5$ & $3.088$ & $2.920$ & $+5.1$ \\
Belief matching & $2.935$ & $2.844$ & $+10.9$ & $3.190$ & $3.073$ & $+13.6$ \\
Correlated matching & $3.497$ & $3.410$ & $+35.7$ & $3.707$ & $3.609$ & $+34.3$ \\
PyMatching & $4.262$ & $4.080$ & $+56.3$ & $4.592$ & $4.299$ & $+54.6$ \\
\end{tabular}
\end{ruledtabular}

\end{table*}

\begin{table*}[tp]
\caption{Willow logical error rates per round in units of $10^{-3}$ with the conventions of Table~\ref{tab:sycamore}. For each basis, the nine, four and one patches at $d=3,5,7$ give $1{,}755{,}000$, $780{,}000$ and $195{,}000$ test shots, respectively. Both fits use all thirteen lengths. The values of $z$ compare paired shot outcomes.}
\label{tab:willow}
% AUTO-GENERATED by sparse-mamba-paper/scripts/render_tables.py from data/ -- DO NOT EDIT BY HAND.
\begin{ruledtabular}
\begin{tabular}{lcccccc}
 & \multicolumn{3}{c}{$Z$ basis} & \multicolumn{3}{c}{$X$ basis} \\
decoder & $\epsilon_{\mathrm{all}}$ ($10^{-3}$) & $\epsilon_{\mathrm{wtd}}$ ($10^{-3}$) & $z$ & $\epsilon_{\mathrm{all}}$ ($10^{-3}$) & $\epsilon_{\mathrm{wtd}}$ ($10^{-3}$) & $z$ \\
\colrule
\multicolumn{7}{l}{\emph{Distance $d=3$ (9 patches, $1.755\times 10^6$ disjoint shots per basis)}} \\
GSMD (3-seed ens.) & $5.74$ & $6.23$ & \textemdash & $6.24$ & $6.72$ & \textemdash \\
Libra (RL prior) & $6.03$ & $6.65$ & $+21.0$ & $6.53$ & $7.17$ & $+21.6$ \\
Harmony (RL prior) & $6.20$ & $6.80$ & $+27.5$ & $6.78$ & $7.33$ & $+27.5$ \\
Correlated matching (RL prior) & $6.31$ & $7.07$ & $+38.2$ & $6.99$ & $7.63$ & $+37.8$ \\
Harmony (SI1000 prior) & $6.47$ & $7.05$ & $+37.9$ & $7.35$ & $7.98$ & $+47.6$ \\
Correlated matching (SI1000 prior) & $6.98$ & $7.81$ & $+63.6$ & $7.61$ & $8.36$ & $+59.0$ \\
\colrule
\multicolumn{7}{l}{\emph{Distance $d=5$ (4 patches, $780{,}000$ disjoint shots per basis)}} \\
GSMD (3-seed ens.) & $3.02$ & $3.19$ & \textemdash & $3.65$ & $3.80$ & \textemdash \\
Libra (RL prior) & $2.93$ & $3.12$ & $-4.4$ & $3.72$ & $3.85$ & $+3.3$ \\
Harmony (RL prior) & $3.37$ & $3.48$ & $+23.0$ & $4.14$ & $4.20$ & $+24.6$ \\
Correlated matching (RL prior) & $3.36$ & $3.59$ & $+35.0$ & $4.26$ & $4.42$ & $+39.7$ \\
Harmony (SI1000 prior) & $3.61$ & $3.73$ & $+41.9$ & $4.32$ & $4.40$ & $+36.6$ \\
Correlated matching (SI1000 prior) & $3.74$ & $4.04$ & $+63.1$ & $4.49$ & $4.71$ & $+54.0$ \\
\colrule
\multicolumn{7}{l}{\emph{Distance $d=7$ (1 patch, $195{,}000$ disjoint shots per basis)}} \\
GSMD (3-seed ens.) & $1.69$ & $1.76$ & \textemdash & $1.81$ & $1.90$ & \textemdash \\
Libra (RL prior) & $1.51$ & $1.57$ & $-16.9$ & $1.80$ & $1.86$ & $-4.8$ \\
Harmony (RL prior) & $1.92$ & $1.91$ & $+8.1$ & $2.25$ & $2.27$ & $+20.8$ \\
Correlated matching (RL prior) & $1.84$ & $1.92$ & $+12.1$ & $2.19$ & $2.28$ & $+25.1$ \\
Harmony (SI1000 prior) & $2.04$ & $2.03$ & $+16.6$ & $2.22$ & $2.29$ & $+22.8$ \\
Correlated matching (SI1000 prior) & $2.08$ & $2.17$ & $+27.8$ & $2.29$ & $2.40$ & $+31.8$ \\
\end{tabular}
\end{ruledtabular}

\end{table*}

\begin{table*}[tp]
\caption{Dependence on the training seed and fit window. Parentheses give the epoch selected on the validation set. The single-model column gives the mean and sample standard deviation of the three unweighted rates. The next two columns give the unweighted and weighted ensemble rates. The last column counts how many of the thirteen lengths give fewer errors for the ensemble than for the reference in Fig.~\ref{fig:hardware_by_round}. $^\dagger$The relative differences use the same reference and both fit weightings, omitting $R=1$ on Sycamore and using all lengths on Willow. Positive differences favor the reference.}
\label{tab:hw_diag}
% AUTO-GENERATED by sparse-mamba-paper/scripts/render_tables.py from data/ -- DO NOT EDIT BY HAND.
\begin{ruledtabular}
\begin{tabular}{lccccccc}
condition & patches & seeds (best ep.) & single-seed $\epsilon_{\mathrm{all}}$ & ens.\ $\epsilon_{\mathrm{all}}$ & ens.\ $\epsilon_{\mathrm{wtd}}$ & vs.\ best$^\dagger$ (unw / wtd) & $\Delta E < 0$ \\
\colrule
\multicolumn{8}{l}{\emph{Sycamore ($\epsilon$ in $10^{-2}$ over $R = 1$--$25$; vs.\ best$^\dagger$ over $R = 3$--$25$; best supplied baseline: tensor network)}} \\
$d=3$, $Z$ & 4 & 42 (2), 43 (1), 44 (1) & $2.918 \pm 0.007$ & $2.896$ & $2.892$ & $-4.2\%$ / $-4.0\%$ & $13/13$ \\
$d=3$, $X$ & 4 & 42 (2), 43 (2), 44 (2) & $2.989 \pm 0.026$ & $2.940$ & $2.964$ & $-6.3\%$ / $-4.7\%$ & $13/13$ \\
$d=5$, $Z$ & 1 & 42 (2), 43 (2), 44 (1) & $2.847 \pm 0.019$ & $2.813$ & $2.672$ & $+0.3\%$ / $-0.2\%$ & $10/13$ \\
$d=5$, $X$ & 1 & 42 (1), 43 (1), 44 (2) & $3.045 \pm 0.016$ & $2.998$ & $2.840$ & $-2.9\%$ / $-3.0\%$ & $12/13$ \\
\colrule
\multicolumn{8}{l}{\emph{Willow ($\epsilon$ in $10^{-3}$; best supplied baseline: Libra with RL prior; $R \in \{10, 30, \ldots, 250\}$)}} \\
$d=3$, $Z$ & 9 & 42 (4), 43 (6), 44 (4) & $5.852 \pm 0.047$ & $5.744$ & $6.233$ & $-4.8\%$ / $-6.3\%$ & $13/13$ \\
$d=3$, $X$ & 9 & 42 (5), 43 (3), 44 (3) & $6.454 \pm 0.074$ & $6.239$ & $6.720$ & $-4.4\%$ / $-6.3\%$ & $13/13$ \\
$d=5$, $Z$ & 4 & 52 (3), 53 (2), 54 (2) & $3.175 \pm 0.068$ & $3.018$ & $3.186$ & $+3.1\%$ / $+2.1\%$ & $4/13$ \\
$d=5$, $X$ & 4 & 52 (3), 53 (3), 54 (2) & $3.832 \pm 0.115$ & $3.648$ & $3.800$ & $-1.9\%$ / $-1.2\%$ & $11/13$ \\
$d=7$, $Z$ & 1 & 42 (1), 43 (5), 46 (3) & $2.074 \pm 0.514$ & $1.687$ & $1.760$ & $+11.8\%$ / $+12.4\%$ & $0/13$ \\
$d=7$, $X$ & 1 & 44 (3), 45 (3), 46 (2) & $1.942 \pm 0.017$ & $1.815$ & $1.904$ & $+0.8\%$ / $+2.4\%$ & $0/13$ \\
\end{tabular}
\end{ruledtabular}

\end{table*}

\section{GPU implementation and performance}
\label{app:gpu_perf}

\subsection{Streaming implementation}
\label{app:streaming}

The benchmarks use one NVIDIA GB200 GPU with a Grace host, Python~3.11.17, PyTorch~2.9.0, CUDA~12.8 and Triton~3.5.0. The host process has access to $36$ CPU cores and uses $32$ OpenMP threads. The simulated circuits use \texttt{bfloat16} and the Willow benchmarks use single precision with TF32 matrix products.

\emph{From measurements to tokens.} For each code block, the CPU retains the most recent $1+\max(2,\Delta t_{\max})$ time slices in a circular buffer, where $\Delta t_{\max}$ is the largest number of preceding slices needed by the detector tables. It also keeps the cumulative parity at each spatial position. The C implementation reads every incoming detector outcome and computes token features only for detectors that fired. The GPU receives the tokens and the permutation that reverses their order within each slice. Both scans process $\mathsf E$ last.

For $n_t$ tokens in slice $t$, the forward and reverse scans perform a total of $2Ln_t$ state updates across the $L$ layers. This count excludes reading the detector outcomes and processing padding. Each code block retains its own scan states, running sum and token count. An empty chunk requires no network update, although returning the previous logical prediction can still require a transfer and synchronization.

\emph{Chunk execution.} A GPU pass processes up to $W$ consecutive time slices. In the Willow throughput benchmark, the real-time variant of AlphaQubit~2 processes $80$ frames at a time and compresses groups of five adjacent frames~\cite[Fig.~S15]{alphaqubit2}. GSMD preserves every token within a chunk.

Two buffers in page-locked host memory allow the CPU to prepare one chunk while the GPU processes the preceding one. We pad the input to a size for which a CUDA graph has been recorded. For $B$ concurrent code blocks, the tokens share a matrix. The starting position and length of each sequence keep the scans and running means separate.

The single-block implementation uses a serial scan for padded lengths up to $24$ tokens. For $B$ blocks the corresponding limit is $24B$ tokens. For larger inputs, Triton kernels compute the contributions of groups of $32$ tokens in parallel, propagate the recurrent state between groups and add the contribution of each incoming state to the corresponding outputs. The recurrent states and running sums use single precision.

\emph{Ensemble decoding.} For Willow at $W=80$, the three models share the feature calculation and reverse permutation. Each model receives a copy of the inputs and runs on a separate CUDA stream on the same GPU. The host averages the three sets of logits in single precision. The single-model timings use seed~44 in the $X$ basis and seed~42 in the $Z$ basis.

\begin{table*}[tp]
\caption{Streaming on one GB200 GPU at $R=120$ for simulations and $R=250$ for Willow. Color denotes the rotating-basis circuit unless marked superdense. For simulations we use $p=0.0015$ for surface and color codes and $p=0.001$ for bicycle codes. The $W=1$ and $W=80$ columns give the mean time per physical round at $B=1$. The labels p50 and p99 denote the median and 99th percentile. \newtext{Decoder latency $t_{\mathrm{dec}}$}, partial-chunk latency (flush) and the highest tested arrival rate $f_{\max}$ meeting the backlog criteria refer to $B=1$, $W=80$. At $B=64$ and $W=80$, the last column gives the time per block per round and, in parentheses, per logical qubit per round. Times and percentiles are averaged over two nodes. For $f_{\max}$ we report the lower of the two node values.}
\label{tab:latency}
% AUTO-GENERATED by sparse-mamba-paper/scripts/render_tables.py from data/ -- DO NOT EDIT BY HAND.
\begin{ruledtabular}
\begin{tabular}{lcccccc}
code & $W{=}1$ & $W{=}80$ & $t_{\mathrm{dec}}$ p50/p99 & flush p50 & $f_{\max}$ & $B{=}64$ /blk (/log) \\
 & ($\mu$s/cyc) & ($\mu$s/cyc) & ($\mu$s) & ($\mu$s) & (kHz) & ($\mu$s/cyc) \\
\colrule
surface $d=3$ & $32.7$ & $3.94$ & $406 / 459$ & $276$ & $250.0$ & $0.40$ \\
surface $d=5$ & $74.6$ & $4.86$ & $508 / 546$ & $331$ & $200.0$ & $0.77$ \\
surface $d=7$ & $108.1$ & $5.88$ & $606 / 651$ & $377$ & $166.7$ & $1.20$ \\
surface $d=9$ & $131.9$ & $7.51$ & $775 / 819$ & $462$ & $125.0$ & $1.80$ \\
surface $d=11$ & $151.4$ & $9.00$ & $916 / 999$ & $478$ & $105.3$ & $2.56$ \\
color $d=5$ & $84.1$ & $6.63$ & $721 / 767$ & $431$ & $142.9$ & $0.93$ \\
color $d=7$ & $127.8$ & $7.60$ & $812 / 871$ & $486$ & $125.0$ & $1.44$ \\
color $d=9$ & $164.2$ & $8.97$ & $945 / 1044$ & $553$ & $105.3$ & $2.09$ \\
color $d=11$ & $194.8$ & $11.07$ & $1155 / 1242$ & $603$ & $83.3$ & $2.92$ \\
superdense color $d=5$ & $104.8$ & $7.23$ & $781 / 832$ & $473$ & $133.3$ & $1.23$ \\
superdense color $d=7$ & $156.2$ & $8.79$ & $919 / 987$ & $520$ & $105.3$ & $2.04$ \\
superdense color $d=9$ & $194.0$ & $11.73$ & $1201 / 1294$ & $634$ & $83.3$ & $3.23$ \\
superdense color $d=11$ & $225.8$ & $15.12$ & $1560 / 1739$ & $717$ & $62.5$ & $4.74$ \\
$[[72,12,6]]$ & $186.7$ & $11.18$ & $1125 / 1224$ & $611$ & $83.3$ & $2.90$ ($0.24$) \\
$[[144,12,12]]$ & $229.6$ & $18.34$ & $1698 / 1843$ & $885$ & $52.6$ & $5.47$ ($0.46$) \\
\colrule
Willow $d=7$ ($X$) & $271.0$ & $10.05$ & $1648 / 1792$ & $612$ & $95.2$ & $2.60$ \\
Willow $d=7$ ($Z$) & $264.6$ & $9.86$ & $1617 / 1753$ & $611$ & $95.2$ & $2.56$ \\
Willow $d=7$ ($X$, 3-ens) & $809.3$ & $18.38$ & $2929 / 3291$ & $1012$ & $51.3$ & \textemdash \\
Willow $d=7$ ($Z$, 3-ens) & $797.1$ & $18.07$ & $2874 / 3221$ & $976$ & $52.6$ & \textemdash \\
\end{tabular}
\end{ruledtabular}

\end{table*}

\subsection{Timing measurements}
\label{app:timing}

\emph{Single-block throughput.} The clock starts with detector outcomes in host memory and stops when the final logits are available on the host. The elapsed time includes state reset, feature extraction, transfers and GPU execution. Circuit preprocessing, compilation, qubit readout and feedback are excluded. Dividing by the number of physical rounds gives the mean decoding time per round.

Each node uses one GPU. We calculate means and percentiles separately on two nodes and average the corresponding values. At $W=80$ and $B=1$, the two node means differ by at most $1.97\%$ of their average across the configurations in Table~\ref{tab:latency}.

The $W=80$ measurements use $1{,}000$ timed shots per node. The simulated timings use seed~42. Each filled GSMD marker in Fig.~\ref{fig:landscape}(a--d) pairs this timing with the mean full-shot accuracy of three independently trained models on $100{,}000$ shots, except for the surface code at $d=11$, where the mean includes two models.

\begin{figure*}[tp]
\centering
\includegraphics[width=\textwidth]{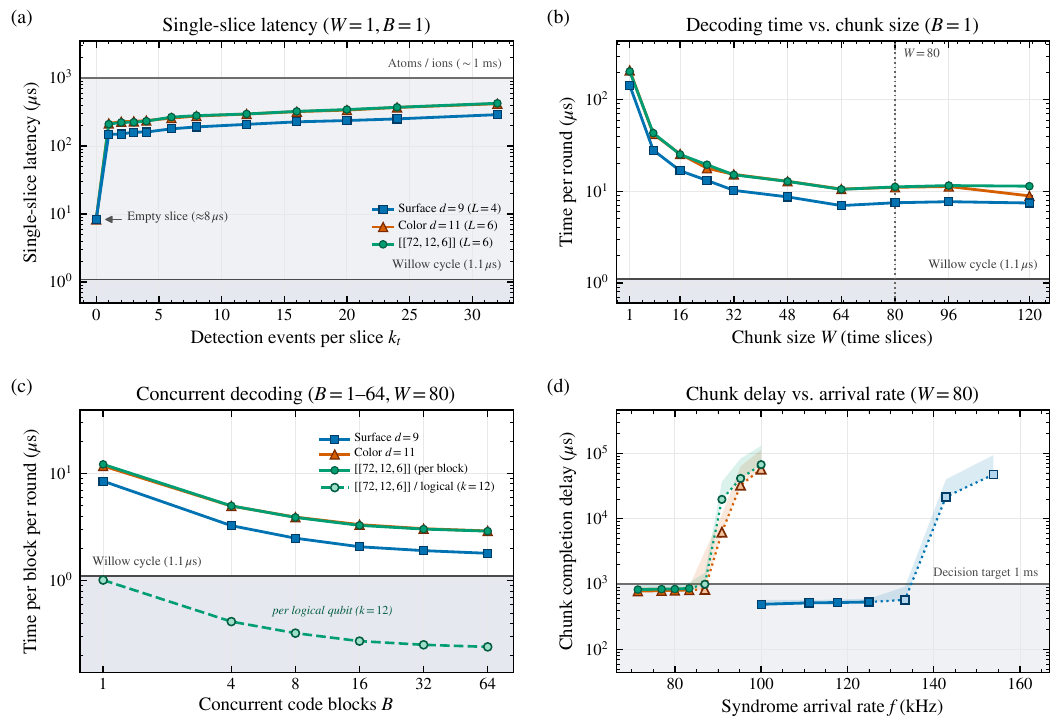}
\caption{\textbf{Streaming performance for the distance-9 surface code, the distance-11 rotating-basis color code and $[[72,12,6]]$.} (a)~Single-slice latency for $k_t$ synthetic detection events at $t=10$. We activate the first $k_t$ positions without an end token. Each node uses $20$ warmups and $200$ timed repetitions, returning the logits to the host after each repetition. Shading spans the median to the 90th percentile. (b)~Mean time per physical round for chunks of up to $W$ time slices, including the final readout slice. Bars span the two node means. At $W=1$, (b) uses the chunked implementation, whereas Table~\ref{tab:latency} uses the specialized single-slice implementation. (c)~Mean time per block per round at $W=80$. The dashed curve gives the time per logical qubit for $[[72,12,6]]$. (d)~Delay from the scheduled arrival of each chunk's last detector outcomes to completion, including chunks without readout. Shading spans the median to the 99th percentile. Pale markers on dotted segments indicate completed trials that failed a stability criterion on at least one node. Trials stopped early are omitted. In panels (b--d), we use the same physical error rates as in the accuracy benchmarks, $p=0.0015$ for the surface and color codes and $p=0.001$ for the bivariate bicycle code. Where visible in (a--c), the horizontal lines mark the $1.1~\mu\mathrm{s}$ Willow cycle and the $1~\mathrm{ms}$ cycle assumed for neutral atoms and trapped ions in Fig.~\ref{fig:landscape}. Panel (d) shows a $1~\mathrm{ms}$ decision target for context.}
\label{fig:latency}
\end{figure*}

The $W=1$ column in Table~\ref{tab:latency} uses the implementation specialized for individual time slices, with one readout per shot. The three ensemble members run sequentially in this implementation. Each node processes $256$ timed shots per single model and $64$ per ensemble. Figure~\ref{fig:latency}(b) varies $W$ within the chunked implementation, including at $W=1$. Each measurement follows eight warmup shots, except for the chunked ensemble, which uses four per value of $W$.

\emph{Concurrent decoding.} For each batch size $B$, we time eight batches of independent shots and divide the elapsed time by $8BR$ to obtain the mean time per block per round. The first batch includes a check against logical predictions from separate single-block evaluations. Figures~\ref{fig:landscape}(e) and~\ref{fig:latency}(c) use the batched implementation even at $B=1$.

For the superdense color code at $d=5$, single-block and batched decoding occasionally give different logical predictions near the decision boundary. At $B=64$, the same shot changes prediction for $W=1,48,64,80$ on both GPUs. For these eight disagreements, both logits lie within $0.0135$ of zero and the predicted probabilities differ by at most $0.50$ percentage points. Across all predictions checked at $B=64$, the largest difference is $1.10$ percentage points. We compare predictions only for the first of eight timed batches at each setting.

For the superdense color code at $d=9,11$ and for $[[144,12,12]]$, differences in logits also interrupted the timing measurements. We repeated the measurements and compared the logical predictions separately. At superdense distance~9, one prediction changed on each GPU for the same shot in the first batch at $B=64$ and $W=1$. At $d=11$, the logits differed in the initial checks at $(B,W)=(32,16),(64,1),(64,16)$, but the logical predictions agreed in each first batch. At $B=64$ and $W=80$, no prediction changed in the first batch for superdense $d=9,11$ or $[[144,12,12]]$.

Dividing the time per block by $k$ gives the cost per logical qubit. For $B$ blocks advancing together, the mean time to process one round across the batch is $B$ times the per-block value. These averages describe aggregate throughput. The time until an individual decision becomes available also depends on how many rounds the decoder processes together and how much earlier work remains.

\emph{\newtext{Decoder latency.}} For GSMD in Fig.~\ref{fig:landscape}(f), we time the final chunk of a replay in which all detector outcomes are available from the start. The clock starts just before processing the final chunk and stops when the logits are available on the host. This includes any wait for earlier GPU work. At $R=120$ and $W=80$, the final chunk contains $41$ slices for the surface, superdense color and bivariate bicycle codes and $40$ for the rotating-basis color code. For Willow at $R=250$, it contains $11$ slices.

To measure the latency of a decision within a chunk, we first synchronize earlier work. The decoder then returns a logical prediction after $1$, $20$, $40$ or $79$ slices. For a single model, we start timing just before supplying the last required time slice, with the preceding slices already buffered. For the ensemble, we start before extracting features for the entire partial chunk. In both cases, timing ends when the logical prediction is available on the CPU. On each node, we evaluate the same $64$ shots at all four positions and take the median of the resulting $256$ latency measurements. We report the average of the two node medians.

\emph{Reference timings.} Table~\ref{tab:baselines} reports averages over two nodes, or three for NV-Fusion at $d\geq7$. The shot counts in the table refer to accuracy. For timing, the GPU reference decoders use $20$ warmup and $200$ timed shots per node. The TCBP-JOBS timing includes the CPU projection of the returned error vector onto logical observables. We check the predicted syndrome outside the timed call. \newtext{For sliding-window Relay-BP, we time the final window call and exclude subsequent processing on the host.} The time per round averages over all windows. For an offline decoder we report the full-shot duration.

For the CPU decoders, PyMatching, Chromobius and NV-Fusion use $200$ warmup and $1{,}000$ timed shots per node. Belief matching uses $20$ and $200$. Tesseract uses $20$ warmup and $200$ timed shots at rotating-basis color $d=5$, two and ten at superdense color $d=9,11$, and three and $30$ elsewhere. BP+LSD uses ten and $100$ on the smaller bicycle code and five and $50$ on the larger code. BP+OSD uses only three shots per node without warmup. Percentiles from these small samples give a rough indication of runtime and do not resolve the far tail.

\emph{Sustained arrival rate.} Incoming detector outcomes follow a fixed schedule at rate $f$, independent of when processing finishes. For each chunk, the delay runs from the scheduled arrival of its last required detector outcomes to completion, including chunks without a readout. We reset the state between shots. A completed trial spans $840$ simulated shots ($100{,}800$ rounds) or $404$ Willow shots ($101{,}000$ rounds).

In units of the arrival period $1/f$, the final delay must be at most $200$, and the 99th percentile in the second half of the trial must be no more than $80$ above the first-half value. The fitted slope of delay at shot boundaries must be at most $10^{-3}$ periods per chunk. For each node, we find the highest tested arrival rate that satisfies these conditions and report the lower of the two rates. These finite trials allow a small positive slope. All single-block trials at $1~\mathrm{MHz}$ stopped early because the delay grew too large.

\subsection{Effect of chunking on the final decision}
\label{app:chunk_accuracy}

The accuracy comparisons use one GPU node and identical checkpoints and shots for each pair of implementations. For the $15$ simulated circuits in Fig.~\ref{fig:landscape}(f), we compare $W=80$ with full-shot decoding on the first $90{,}000$ shots of each test set. For Willow at $d=7$, the comparison covers $15{,}000$ test shots at $R=250$ for each basis and model count. A single length cannot determine the effect of chunking on the fitted rates in Fig.~\ref{fig:real}.

The simulated reference uses the standard \texttt{bfloat16} forward pass. For Willow, we remove internal casts to \texttt{bfloat16} from the full-shot Mamba-3 implementation and use single-precision inputs with \texttt{tf32x3} dot products. We also compare against the unmodified full-shot implementation to assess sensitivity to this choice.

With the chunked decoder first in Eq.~\eqref{eq:mcnemar}, $n_{10}$ counts shots on which only the chunked decoder fails and $n_{01}$ those on which only the reference fails. For $N$ shots, the observed increase in failure fraction is $\widehat\Delta=(n_{10}-n_{01})/N$. The one-sided test for an increase uses the upper binomial tail at $n_{10}$ for $n_{10}+n_{01}$ trials with success probability $1/2$.

With the full-shot batch sizes used for the timing comparisons, the largest absolute difference was $16$ failures in $90{,}000$ shots for superdense color at $d=5$. Streaming failed on $12{,}017$ shots and full-shot decoding on $12{,}001$. Of the discordant pairs, 70 failed only in streaming and 54 only in full-shot decoding, giving a one-sided McNemar $p$-value of approximately $0.0889$. The smallest one-sided $p$-value for the simulated circuits was $0.0717$ for $[[144,12,12]]$, with $484$ failures at $W=80$ and $477$ in full-shot decoding. Twelve shots failed only at $W=80$ and five only in full-shot decoding. On Willow, the maximum difference was eight failures against the modified reference and the smallest one-sided $p$-value was $0.058$. At matched precision, the comparison with the specialized $W=1$ implementation uses the first $2{,}000$ simulated shots or $3{,}000$ Willow shots. At most three simulated shots and one Willow shot per comparison change failure status. For superdense color at $d=5$, $W=80$ and $W=1$ produced 268 and 269 failures, respectively. One shot failed only at $W=80$ and two only at $W=1$ ($p=0.875$). For superdense $d=7,9,11$, the corresponding counts at $W=80$ and $W=1$ were $118$ and $116$, $86$ and $84$, and $84$ and $83$, respectively.

For the distance-11 surface code, $W=80$ and full-shot decoding give 59 and 57 failures, respectively, on the same $90{,}000$ shots. In the separate comparison with $W=1$, none of the $2{,}000$ shots changes failure status.

For the rotating-basis color code at $d=11$ and $p=0.0015$, streaming at $W=80$ gives $1{,}520$ failures on the first $90{,}000$ shots. Full-shot decoding of the same shots gives $1{,}533$ failures with the batch size of $128$ used for the timing comparison and $1{,}544$ with the batch size of $512$ used for the accuracy benchmark. The cause of this difference remains unclear.

On $15{,}000$ Willow shots in the $Z$ basis, seed~42 gives $5{,}288$ failures at $W=80$, versus $5{,}280$ for the modified full-shot reference and $5{,}315$ for the unmodified \texttt{bfloat16} reference. At matched precision, the three-model ensemble fails on 787 of $3{,}000$ shots at $W=80$ and 786 at $W=1$. Only one shot changes failure status ($p=0.5$).

At the $0.025$ significance level, none of the paired tests detected a loss of accuracy for $W=80$. These tests do not establish equal accuracy.

\FloatBarrier

\clearpage
% APS author lists, scoped to the bibliography generated by apsrev4-2.bst.
% Keep all names through 20, and retain collaboration names in parentheses.
\ExplSyntaxOn
\seq_new:N \l_paper_names_seq
\seq_new:N \l_paper_teams_seq
\cs_new_protected:Npn \paper_read_name:w #1#2#3 \q_stop
  {
    % A collaboration can be a BibTeX field or a braced Zotero creator.
    \str_if_eq:nnTF {#1} {collaboration}
      { \seq_put_right:Nn \l_paper_teams_seq {#2} }
      {
        \regex_match:nnTF { \A \c{bibnamefont} \cB. \cB. } {#2}
          { \seq_put_right:Nn \l_paper_teams_seq {#2} }
          { \seq_put_right:Nn \l_paper_names_seq {#2} }
      }
  }
\cs_new_protected:Npn \paper_authors:n #1
  {
    \group_begin:
    \seq_clear:N \l_paper_names_seq
    \seq_clear:N \l_paper_teams_seq
    % Separate the top-level \bibinfo fields, skipping the empty prefix.
    \seq_set_split:Nnn \l_tmpa_seq { \bibinfo } {#1}
    \seq_pop_left:NN \l_tmpa_seq \l_tmpa_tl
    \seq_map_inline:Nn \l_tmpa_seq { \paper_read_name:w ##1 \q_stop }
    \bool_if:nTF
      {
        \seq_if_empty_p:N \l_paper_names_seq ||
        ( \seq_if_empty_p:N \l_paper_teams_seq &&
          \int_compare_p:n { \seq_count:N \l_paper_names_seq <= 20 } )
      }
      {#1}
      {
        \int_compare:nNnTF { \seq_count:N \l_paper_names_seq } > {20}
          { \seq_item:Nn \l_paper_names_seq {1} ~\emph{et~al.} }
          { \seq_use:Nnnn \l_paper_names_seq {~and~} {,~} {,~and~} }
        \seq_if_empty:NF \l_paper_teams_seq
          { \space(\seq_use:Nn \l_paper_teams_seq {,~}) }
        ,\space
      }
    \group_end:
  }
\cs_set_protected:Npn \bibfield #1#2
  { \str_if_eq:nnTF {#1} {author} { \paper_authors:n {#2} } {#2} }
\ExplSyntaxOff

\end{document}